\documentclass[aps,floats,floatfix,showpacs,amssymb,prd,twocolumn,superscriptaddress,nofootinbib,longbibliography,10pt]{revtex4-2}

\usepackage{amssymb,amsmath,verbatim,mathtools,needspace,enumitem,etoolbox,graphicx,physics,microtype,afterpage,bigints,textcomp,gensymb,tabularx,bm,booktabs,multirow,ragged2e,nicefrac,colortbl,scalerel,comment}
\usepackage[nolist,nohyperlinks]{acronym}
\usepackage[dvipsnames]{xcolor}
\definecolor{linkcolor}{rgb}{0.0,0.3,0.5}
\definecolor{lightblue}{RGB}{200,220,240}
\definecolor{dodgerblue}{HTML}{1E90FF}
\definecolor{MidnightBlueLight}{RGB}{239,239,251}
\usepackage[unicode, colorlinks=true, linkcolor=linkcolor, citecolor=linkcolor, filecolor=linkcolor,urlcolor=linkcolor, pdfusetitle]{hyperref}
\usepackage[all]{hypcap}
\usepackage[T1]{fontenc}
\usepackage[utf8]{inputenc}
\usepackage{orcidlink}
\makeatletter
\newcommand{\partialvardoiint}{\mathop{\mathpalette\make@partialvardoiint\relax}\nolimits}
\newcommand{\make@partialvardoiint}[2]{%
  \begin{tikzpicture}[baseline=(int.base), inner sep=0, outer sep=0]    
    \node (int) at (0,0) {};
    \def\stadiumwidth{0.55em}
    \def\stadiumheight{0.45em}
    \def\stadiumrounded{0.24em}
    
    \ifx#1\displaystyle
      \def\sc{1.0}
    \else\ifx#1\textstyle
      \def\sc{0.9}
    \else
      \def\sc{0.7}
    \fi\fi
    \draw[line width=0.04em, rounded corners=\stadiumrounded] 
      ([shift={(-\stadiumwidth/2, -\stadiumheight/2)}]int.center) 
      rectangle 
      ([shift={(\stadiumwidth/2, \stadiumheight/2)}]int.center);
    
  \end{tikzpicture}
}
\makeatother
\usepackage{bm}
\renewcommand{\vec}[1]{\bm{#1}}

\makeatletter
\newcommand*{\balancecolsandclearpage}{\close@column@grid \cleardoublepage \twocolumngrid}
\makeatother

\usepackage{lipsum}

\newcommand{\jhu}{\affiliation{William H. Miller III Department of Physics and Astronomy,\\ Johns Hopkins University, 3400 North Charles Street, Baltimore, Maryland, 21218, USA}}
\newcommand{\aei}{\affiliation{Max Planck Institute for Gravitational Physics (Albert Einstein Institute), \\
Am Mühlenberg 1, D-14476 Potsdam, Germany}}

\begin{document}

\title{The impact of detector design on inspiral tests of general relativity with Cosmic Explorer and Einstein Telescope}

\author{Tayyaba Noureen\texorpdfstring{\,}{ }\orcidlink{0009-0009-5416-7862}}\email{tnouree1@jh.edu}
\jhu

\author{Luca Reali\texorpdfstring{\,}{ }\orcidlink{0000-0002-8143-6767}}\jhu\aei

\author{Francesco Iacovelli\texorpdfstring{\,}{ }\orcidlink{0000-0002-4875-5862}}\jhu

\author{Emanuele Berti\texorpdfstring{\,}{ }\orcidlink{0000-0003-0751-5130}}\jhu

\date{\today}

\begin{abstract}

Next-generation (XG) gravitational-wave (GW) observatories, such as Cosmic Explorer (CE) and the Einstein Telescope (ET), will enable precision tests of general relativity with high signal-to-noise ratio observations. We forecast constraints on parametrized post-Newtonian (PN) inspiral-phase deviations across different detector networks, systematically assessing the impact of CE mirror coatings, circulating optical power, and low-frequency sensitivity at different PN orders. We implement deviations at arbitrary PN order in the \texttt{IMRPhenomD} and \texttt{IMRPhenomHM} waveform models within \texttt{gwfast}, and perform Fisher-matrix forecasts for a one-year binary black hole catalog informed by LIGO-Virgo-KAGRA observations through the first half of the fourth observing run. We combine single-event constraints using three statistical frameworks with different assumptions about the population distribution of deviations, and map the resulting bounds onto specific modified theories of gravity. We find that networks including CE and ET can improve current constraints by approximately 1.5--3 orders of magnitude. Lowering the CE low-frequency cutoff from 15 to 7 Hz strengthens the bounds by factors of approximately 5 at $-4$PN and 3 at $-1$PN, exceeding the improvements from mirror-coating and circulating-power choices. Including higher-order harmonics further improves population-level constraints by factors of 1.2--2.4. These results quantify the impact of detector design on fundamental-physics objectives, contributing to the CE Science Traceability Matrix effort.

\end{abstract}

\maketitle
\begin{acronym}
    \acro{GW}{gravitational-wave}
    \acro{PSD}{power spectral density}
    \acro{ASD}{amplitude spectral density}
    \acro{GR}{general relativity}
    \acro{CBC}{compact binary coalescence}
    \acro{BH}{black hole}
    \acro{NS}{neutron star}
    \acro{BBH}{binary black hole}
    \acro{BNS}{binary neutron star}
    \acro{NSBH}{neutron star-black hole}
    \acro{SFR}{star formation rate}
    \acro{LVK}{LIGO-Virgo-KAGRA}
    \acro{ET}{Einstein Telescope}
    \acro{CE}{Cosmic Explorer}
    \acro{PE}{parameter estimation}
    \acro{SGWB}{stochastic gravitational wave background}
    \acro{PN}{post-Newtonian}
    \acro{ppE}{parametrized post-Einsteinian}
    \acro{SNR}{signal-to-noise ratio}
    \acro{STM}{Science Traceability Matrix}
    \acro{XG}{next generation}
    \acro{LISA}{Laser Interferometer Space Antenna}
    \acro{FTI}{Flexible Theory-Independent}
    \acro{GCR}{Geometry Comparison Report}
    \acro{STM}{Science Traceability Matrix}
    \acro{TIGER}{Test Infrastructure for GEneral Relativity}
    \acro{EdGB}{Einstein-dilaton-Gauss-Bonnet}
    \acro{dCS}{dynamical Chern-Simons}
\end{acronym}

\section{Introduction}

Over the past decade, the \ac{LVK} Collaboration~\cite{LIGOScientific:2014pky,Virgo:2014yos,Aso:2013eba} has detected a growing population of \ac{BBH}, \ac{BNS}, and \ac{NSBH} mergers~\cite{LIGOScientific:2026wfs}, opening unprecedented opportunities to test the predictions of \ac{GR} in its strong-field regime~\cite{LIGOScientific:2016lio,LIGOScientific:2026qni,LIGOScientific:2026fcf,LIGOScientific:2026wpt,LIGOScientific:2026oim}. Although \ac{GR} has successfully passed all observational tests to date, its validity in regimes that have yet to be explored remains an open question. More broadly, the challenges in reconciling \ac{GR} with quantum mechanics, together with fundamental questions surrounding the nature of dark matter and dark energy, provide strong motivation to investigate modified theories of gravity~\cite{Will:2014kxa,Yunes:2013dva,Berti:2015itd}. 

Many tests of \ac{GR} using \ac{GW} observations have been developed over the years and extensively applied by the \ac{LVK}, probing different stages of compact binary coalescence and different aspects of gravitational dynamics~\cite{LIGOScientific:2026qni,LIGOScientific:2026fcf,LIGOScientific:2026wpt}. These include tests of the inspiral dynamics~\cite{Blanchet:1994ez,Blanchet:1994ex,Arun:2006yw,Yunes:2009ke,Berti:2018cxi,Mehta:2022pcn}, consistency tests between the inspiral and post-inspiral portions of the signal~\cite{Hughes:2004vw,Ghosh:2016qgn}, measurements of \ac{BH} quasinormal modes~\cite{Detweiler:1980gk,Dreyer:2003bv,Berti:2005ys,Berti:2009kk,Berti:2018vdi,Berti:2025hly}, and searches for modifications to \ac{GW} propagation~\cite{Will:1997bb,Berti:2004bd,Mirshekari:2011yq,Ezquiaga:2017ekz,Sakstein:2017xjx,Baker:2017hug,Creminelli:2017sry,Belgacem:2018lbp,deRham:2018red,Ezquiaga:2018btd,Ng:2023jjt}. Among these approaches, parametrized tests of the inspiral waveform are particularly promising and powerful. During the inspiral, the orbital evolution of compact binaries can be described through a \ac{PN} expansion, in which relativistic corrections to the \ac{GW} phase are organized according to successive powers of the orbital velocity. Allowing the \ac{PN} coefficients to deviate from their \ac{GR} predictions enables theory-agnostic tests without committing to a particular modified theory.

To date, \ac{LVK} observations have placed increasingly stringent constraints on \ac{PN} coefficients, finding no conclusive evidence for deviations from \ac{GR}~\cite{LIGOScientific:2016lio,LIGOScientific:2026qni,LIGOScientific:2026fcf,LIGOScientific:2026oim}.
The precision of these measurements is limited by the sensitivity of current interferometers and by the relatively small number of detected signals. More fundamentally, these studies face difficulties posed by
the many different ways in which \ac{GR} deviations could affect the waveform~\cite{Berti:2015itd,Payne:2024yhk,Bernard:2025dyh}, as well as challenges in identifying small deviations in observational data~\cite{Will:2014kxa}. In particular, non-stationary or non-Gaussian noise~\cite{Kwok:2021zny,Reali:2023eug}, environmental effects~\cite{Roy:2024rhe}, inaccuracies in waveform modeling~\cite{Moore:2021eok,Hu:2022bji,Brown:2024joy,Chandramouli:2024vhw}, and shortcomings in \ac{PE}~\cite{Sanger:2024axs} can introduce systematic biases that may mimic a deviation from \ac{GR}. 

The \ac{XG} of ground-based \ac{GW} observatories, namely \ac{CE}~\cite{Reitze:2019iox,Evans:2021gyd,Evans:2023euw} in the US and the \ac{ET}~\cite{Punturo:2010zz,ET:2019dnz,ET:2025xjr} in Europe, will transform our ability to perform precision tests of gravity. Their enhanced sensitivity will enable thousands of detections with \ac{SNR} $>100$ while providing access to a much broader range of source masses and redshifts~\cite{Borhanian:2022czq,Iacovelli:2022bbs,Gupta:2023lga,Branchesi:2023mws}. Crucially, the improved low-frequency sensitivity will allow for observations of many more inspiral cycles compared to current interferometers, and increase the information available to constrain modifications to the \ac{PN} phase evolution. The broader diversity of sources, combined with substantially larger event catalogs, may also help disentangle actual \ac{GR} deviations from systematic biases~\cite{Kejriwal:2025jao}. At the same time, the increased precision of \ac{XG} observations will place more stringent demands on waveform accuracy~\cite{Moore:2021eok,Kapil:2024zdn,Dhani:2024jja,Hu:2022bji} %
and on our ability to control instrumental and astrophysical systematics~\cite{Gupta:2024gun}. Therefore it is important to quantify the expected improvements in tests of \ac{GR} and to understand their dependence on detector sensitivity. 

Previous studies have investigated the prospects for parametrized inspiral tests of \ac{GR} with \ac{XG} detectors. The authors of Ref.~\cite{Perkins:2020tra} adopted the \ac{ppE} framework~\cite{Yunes:2009ke,Cornish:2011ys,Chatziioannou:2012rf} to forecast constraints from various combinations of current and future detectors, including multiband observations between ground-based instruments and the \ac{LISA}~\cite{LISA:2017pwj,LISA:2024hlh}. They also translated theory-agnostic \ac{ppE} bounds into constraints on several modified theories of gravity~\cite{Chamberlain:2017fjl,Tahura:2018zuq}. Their analysis did not assess the impact of detector design choices, employed a waveform model restricted to the dominant mode, and combined information across events by implicitly assuming a common phenomenological deviation parameter across the entire population~\cite{Zimmerman:2019wzo}. More recently, the authors of Ref.~\cite{Begnoni:2025mtz} explored the prospects for parametrized inspiral tests with \ac{ET}, adopting the \ac{TIGER} framework~\cite{Li:2011cg,Agathos:2013upa,Meidam:2017dgf} and considering waveform models with higher-order harmonics. They employed a hierarchical approach to combine individual-event constraints, allowing for a distribution of deviations across the population, and compared different \ac{ET} configurations. A \ac{PE} forecast study with an individual BBH for different \ac{ET} configurations was also performed in Ref.~\cite{Crescimbeni:2026dvg}. Their studies however focused exclusively on \ac{ET} and did not convert the resulting agnostic bounds into constraints on specific theories. Complementary forecasts employed the \ac{FTI} framework~\cite{Mehta:2022pcn,Piarulli:2025rvr}, including predictions for the measurement of spin-induced quadrupole moments with \ac{XG} detectors~\cite{Sanger:2026kgs}. Forecasts on \ac{FTI} tests have also been carried out for the \ac{ET} \ac{GCR}~\cite{etgcr,Buonanno:2026ddj} and for the test-of-\ac{GR} document of the \ac{CE} \ac{STM}~\cite{CESTM}.

In this work we perform a detailed forecast of  constraints on parametrized modifications to the inspiral \ac{PN} coefficients achievable with different networks of \ac{XG} detectors. We implement phase deviations at arbitrary \ac{PN} order in the inspiral portions of the \texttt{IMRPhenomD}~\cite{Khan:2015jqa,Husa:2015iqa} and \texttt{IMRPhenomHM}~\cite{London:2017bcn,Kalaghatgi:2019log} waveform models, the latter including contributions from higher-order modes. We consider a one-year \ac{BBH} catalog consistent with the fourth Gravitational-Wave Transient Catalog (GWTC-4.0) \ac{LVK} results~\cite{LIGOScientific:2025pvj}, and we estimate individual-event constraints on \ac{PN} deviations though a Fisher-information analysis. We implement both the modified waveform models and the Fisher-matrix calculation in the \href{https://github.com/CosmoStatGW/gwfast}{\texttt{gwfast}} package~\cite{Iacovelli:2022bbs,Iacovelli:2022mbg}. We then combine the single-event constraints using three different statistical techniques, corresponding to different assumptions on the distribution of \ac{GR} deviations across the source population. We convert the resulting theory-independent constraints into projected bounds on the coupling parameters of several modified theories of gravity. Most importantly, we systematically assess the impact of specific \ac{CE} instrument design choices (such as mirror coating, circulating optical power, and low-frequency sensitivity) on the constraints achieved on \ac{GR} deviations. This work was carried out in the context of the \ac{CE} \ac{STM} study, an ongoing effort to clearly define science objectives for \ac{CE} and connect them to quantitative detector performance requirements~\cite{CESTM}.

The rest of the paper is organized as follows. In Sec.~\ref{sec:methods} we summarize our implementation of parametrized inspiral deviations, the Fisher-information formalism, and the different frameworks used to combine individual-event constraints into population-level bounds. In Sec.~\ref{sec:population and networks} we describe the \ac{BBH} population and the detector networks we consider in our analysis. In Sec.~\ref{sec:results} we present our results for both theory-agnostic and theory-specific constraints, with emphasis on the impact of different networks and \ac{CE} design choices. In Sec.~\ref{sec:conclusions} we draw our conclusions. In Appendix~\ref{sec:appendixjacobian} we describe the formalism to convert Fisher-matrix constraints on parametrized \ac{PN} deviations into bounds on the parameters of selected modified theories of gravity. In Appendix~\ref{sec:appendixhm} we discuss the impact of including higher-order waveform harmonics in the our test of \ac{GR}.

Throughout the paper we use geometrical units $(G=c=1)$ and we assume a flat $\rm{\Lambda CDM}$ cosmological model with parameters from the Planck 2018 analysis~\cite{Planck:2018vyg}. 

\section{Methods}
\label{sec:methods}

\subsection{Modifications to the waveform}
\label{subsec:waveform_modifications}

In the stationary-phase approximation, the frequency-domain phase of the $(\ell,m)$ multipole of a quasi-circular binary during the inspiral can be written as~\cite{Blanchet:2013haa}
\begin{align}
    \Psi_{\ell m}(f) =\ & 2\pi ft_c + \Phi_c -\frac{\pi}{4} \notag \\
    &+ \frac{3}{128\eta\,v^5}\frac{|m|}{2}\sum_i(\phi_i+\phi_{il}\log v)v^i\,.
    \label{eq:gr_phase}
\end{align}
Here $v=[2\pi (1+z)Mf/|m|]^{1/3}$, $f$ is the \ac{GW} frequency, $M=m_1+m_2$ the total source-frame mass, $\eta=m_1 m_2/M^2$ the symmetric mass ratio, and $z$ the redshift; $t_c,\,\Phi_c$ denote the time and phase at coalescence, while $\phi_i$ and $\phi_{il}$ are the \ac{PN} coefficients at relative order $i/2$, where the subscript $l$ refers to the coefficients of the logarithmic terms. The indices $(\ell,m)$ label multipoles in the spin-weighted spherical-harmonic decomposition of the waveform.

Following Refs.~\cite{Li:2011cg,Agathos:2013upa,Meidam:2017dgf}, we agnostically parametrize potential deviations from \ac{GR} by modifying one \ac{PN} coefficient at a time,
\begin{equation}
    \phi_i \to (1+\delta\phi_i)\phi_i^{\rm GR}\,.
\end{equation}
For \ac{PN} orders with non-zero \ac{GR} coefficients, $\delta\phi_{i,il}$ thus represents a fractional shift of the full \ac{GR} \ac{PN} coefficient. This prescription differs slightly from the standard \ac{LVK} \ac{TIGER} pipeline~\cite{LIGOScientific:2026fcf}, in which each \ac{PN} coefficient is separated into non-spinning and spin-dependent contributions, and fractional deviations are introduced only in the non-spinning part.
For \ac{PN} orders at which the \ac{GR} coefficient vanishes, a fractional deviation is not defined. We therefore introduce absolute deviations $\phi_i=\delta \phi_{i}$ at $-4$\ac{PN} ($i=-8$), $-1$\ac{PN} ($i=-2$), and $0.5$\ac{PN} ($i=1$) orders. We do not perform our analysis on the $2.5$\ac{PN} non-logarithmic term, as it is completely degenerate with the coalescence phase. However, we consider %
fractional deviations $\phi_{il}$ to the non-vanishing logarithmic terms at $2.5$\ac{PN} ($i=5$) and $3.5$\ac{PN} ($i=7$).

Our study focuses primarily on deviations at $-4$\ac{PN}, $-1$\ac{PN}, $1$\ac{PN}, and $2$\ac{PN}, which we then map onto parameters of selected modified theories of gravity~\cite{ParticleDataGroup:2026mpi} (see Appendix~\ref{sec:appendixjacobian}). We also focus on the $1.5$\ac{PN} contribution, which contains the leading-order tail term and provides a test of the nonlinear structure of GR~\cite{Blanchet:1994ez,Blanchet:1994ex}.

We implement this parametrization in the \texttt{IMRPhenomD}~\cite{Khan:2015jqa,Husa:2015iqa} and \texttt{IMRPhenomHM}~\cite{London:2017bcn,Kalaghatgi:2019log} waveform models available in the \texttt{gwfast} package~\cite{Iacovelli:2022bbs,Iacovelli:2022mbg}. The former includes only the dominant $(\ell, |m|) = (2,2)$ mode, whereas the latter additionally includes the $(2,1)$, $(3,3)$, $(3,2)$, $(4,4)$, and $(4,3)$ higher-order harmonics. Both models assume quasi-circular orbits and component spins aligned with the orbital angular momentum; we leave a study of the effect of spin precession to future work. 

We modify only the inspiral phase of the (2,2) mode as defined in the model ($(1+z)Mf < 0.018$)~\cite{Khan:2015jqa}. The deviations then affect the later stages of the coalescence through coefficients that enforce continuity between the inspiral, merger and ringdown portions of the model. In \texttt{IMRPhenomHM}, the phases of higher-order modes are constructed from the $(2,2)$ phase through the model's frequency mapping~\cite{London:2017bcn}. Consequently, the higher modes inherit the deviation rescaled by $m/2$ evaluated at the corresponding orbital frequency.

\subsection{Single-event constraints}
\label{subsec:single_event_constraints}

For a given \ac{GW} signal $h$, we assess its detectability by computing the optimal \ac{SNR} 
\begin{equation}
    \mathrm{SNR}=\sqrt{\left(h\,|\,h\right)}\,,
    \label{eq:snr}
\end{equation}
where $(\cdot\,|\,\cdot)$ denotes the noise-weighted inner product
\begin{equation}
    (a\,|\,b) = 2\int_{f_{\rm low}}^{f_{\rm max}}\frac{\tilde{a}(f)\,\tilde{b}^*(f) + \tilde{a}^*(f)\,\tilde{b}(f)}{S_n(f)}\,{\rm d}f\,.
\end{equation}
Here, we denote the Fourier transform with a tilde, the complex conjugate with an asterisk, and the detector noise \ac{PSD} as $S_n(f)$. The integration extends from the detector's low-frequency cutoff $f_{\rm low}$ to the waveform model's upper frequency cutoff $f_{\rm max}=0.3/[(1+z)M]$.%

Since we forecast the constraining capabilities of several detector networks on catalogs of order $\mathcal{O}(10^4)$ events, performing full Bayesian \ac{PE} for each resolved event is computationally unfeasible. We thus estimate measurement errors on individual events with the linear signal (high-\ac{SNR}) approximation~\cite{Vallisneri:2007ev}. We model the likelihood for each detected source as a multivariate Gaussian distribution centered at the maximum-likelihood 
\begin{equation}
\label{eq:fisherlike}
    -2\ln\mathcal{L}(d\,|\,\vec{\lambda}) = 
    \bigl(\vec{\lambda} - \vec{\lambda}^{\rm ML}\bigr)^{\rm T}\,\Gamma\,\bigl(\vec{\lambda} - \vec{\lambda}^{\rm ML}\bigr) + \rm{const.}\,,
\end{equation}
where
\begin{equation}
    \Gamma_{\alpha\beta} = \left(\frac{\partial h}{\partial\lambda^\alpha}\,\middle|\,\frac{\partial h}{\partial\lambda^\beta}\right)
\end{equation}
is the Fisher matrix, and 
\begin{equation}
\vec{\lambda} = \bigl\{\mathcal{M}_z, 
\eta, D_{\rm L},
\vartheta, \varphi, \psi, \iota,
\Phi_{c}, 
t_{c},
\chi_{1,z},
\chi_{2,z},
\delta\phi_i
\bigr\} \,.
\label{eq:params_def}
\end{equation}
Here, $\mathcal{M}_z = \mathcal{M}_c (1+z)$ is the detector-frame chirp mass, with $\mathcal{M}_c=(m_1m_2)^{3/5}/(m_1+m_2)^{1/5}$, $D_{\rm L}$ is the luminosity distance, %
$\vartheta$ and $\varphi$ are the equatorial sky coordinates, $\psi$ is the polarization angle, $\iota$ is the inclination between the orbital angular momentum and the line of sight, $\chi_{1,z}$ and $\chi_{2,z}$ are the spin components aligned with the orbital angular momentum, and $\delta\phi_i$ is the single deviation coefficient being tested in a given analysis. In the following, we refer to all parameters except for $\delta\phi_i$ as ``\ac{GR} parameters.'' %
We denote the maximum likelihood parameters by $\vec{\lambda}^{\rm ML}$. 

In general, the maximum likelihood parameters differ from their true values both because of statistical fluctuations due to instrumental noise $n$, and systematic deviations due to inaccurate waveform modeling $\delta h$:
\begin{equation}
    \begin{aligned}
        \vec{\lambda}^{\rm ML} &= \vec{\lambda}^{\rm true} + \Delta\vec{\lambda}^{\rm stat} + \Delta\vec{\lambda}^{\rm sys}\\ 
        &= \vec{\lambda}^{\rm true} + \Gamma^{-1}\left(\frac{\partial h}{\partial\vec{\lambda}}\,\middle|\,n\right) + \Gamma^{-1}\left(\frac{\partial h}{\partial\vec{\lambda}}\,\middle|\,\delta h\right)\,.
\end{aligned}
\end{equation}
We assume that the underlying \ac{GW} signals follow \ac{GR} ($\delta\phi_i^{\rm true} = 0$), and neglect waveform systematics ($\Delta\delta\phi_i^{\rm sys}=0$). Our forecasts on the deviation parameter $\delta\phi_i$ therefore quantify how tightly deviations at each \ac{PN} order can be constrained when the observed signals are consistent with \ac{GR}. %
The only term we have left is $\Delta\delta\phi_i^{\rm stat}$, which under the assumption of stationary Gaussian noise is normally distributed around the true value
\begin{equation}
    \Delta\delta\phi_i^{\rm stat} \sim \mathcal{N}\bigl(0,\sigma^2_{\delta\phi_i}\bigr)\,,
\end{equation}
with variance $\sigma_{\delta\phi_i}^2 = \bigl(\Gamma^{-1}\bigr)_{\delta\phi_i\delta\phi_i}$. The Fisher matrix is evaluated at the true parameters, as it is independent of noise realizations~\cite{Vallisneri:2011ts}.%

Marginalizing the likelihood of Eq.~\eqref{eq:fisherlike} over the \ac{GR} parameters, the single-event likelihood for the deviation parameter is
\begin{equation}
\label{eq:marginalfisherlike}
\mathcal{L}(d\,|\,\delta\phi_i) \propto
\exp\!\left[-\frac{1}{2}\,\frac{\bigl(\delta\phi_i - \delta\phi_i^{\rm ML}\bigr)^2}{\sigma^2_{\delta\phi_i}}\right]\,.
\end{equation}
The evidence for a deviation from \ac{GR} can be quantified through the Bayes factor between the non-\ac{GR} hypothesis and the \ac{GR} hypothesis, the latter corresponding to $\delta\phi_i=0$. For nested models such as in our case, and assuming common priors on the \ac{GR} parameters, the Bayes factor can be computed via the Savage-Dickey density ratio~\cite{Dickey:1971} %
\begin{equation}
    \label{eq:bayesdef}
    \mathcal{B} = \frac{\mathcal{Z}_{\rm nonGR}}{\mathcal{Z}_{\rm GR}} = \frac{\pi(\delta\phi_i=0)}{p(\delta\phi_i=0\,|\,d)}\,,
\end{equation}
where $\mathcal{Z}$ denotes the Bayesian evidence, and $\pi(\delta\phi)$ and $p(\delta\phi_i\,|\,d)$ are the prior and the marginal posterior on the deviation parameter, respectively. Plugging in Eq.~\eqref{eq:marginalfisherlike}, one gets
\begin{equation}
    \mathcal{B} =\!\frac{\int \exp\!\left[-\frac{(\delta\phi_i-\delta\phi_i^{\rm ML})^2}{2\sigma_{\delta\phi_i}^2}\right]\pi(\delta\phi_i)\,\mathrm{d}\delta\phi_i}
                {\exp\!\left[-\frac{(\delta\phi_i^{\rm ML})^2}{2\sigma_{\delta\phi_i}^2}\right]}\,.
    \label{eq:Bayesint}
\end{equation}

Previous Fisher-based forecasts have sometimes omitted the explicit prior contribution when computing the Bayes factors~\cite{Moore:2021eok,Hu:2022bji}. In practice, this is equivalent to assuming a uniform prior with width $\Delta = 1 \gg \sigma_{\delta\phi_i}$, such that
\begin{equation}
    \label{eq:bayesflatprior}
    \log\mathcal{B} = \log(\sqrt{2\pi}\sigma_{\delta\phi_i}) + \frac{1}{2}\left(\frac{\delta\phi_i^{\rm ML}}{\sigma_{\delta\phi_i}}\right)^2\,.
\end{equation}
The first term is the Occam penalty associated with the additional parameter, which is negative in the broad-prior limit $\sigma_{\delta\phi_i}\ll 1$ and thus penalizes the non-\ac{GR} hypothesis. The second term is positive and rewards an improved fit relative to \ac{GR}. However, for poorly constrained events, the Fisher uncertainty $\sigma_{\delta\phi_i}$ can be comparable to or larger than the implicit prior width, invalidating the underlying assumption. In this regime, Eq.~\eqref{eq:bayesflatprior} can spuriously favor the non-\ac{GR} hypothesis for events that are actually simply uninformative.

To obtain a well-defined Bayes factor, we introduce a Gaussian prior centered on \ac{GR}
\begin{equation}
    \pi(\delta\phi_i) = \mathcal{N}\bigl(0,\Delta^2\bigr)\,,
\end{equation}
with standard deviation $\Delta=1$.
The integral in Eq.~\eqref{eq:Bayesint} can still be computed analytically, yielding
\begin{equation}\label{eq:Bayes_final}
    \begin{aligned}
    2\log\mathcal{B}\!=\!-\log\left(\!1+\frac{\Delta^2}{\sigma_{\delta\phi_i}^2}\!\right)+ \left(\!\frac{\delta\phi_i^{\rm ML}}{\sigma_{\delta\phi_i}}\!\right)^2\frac{\Delta^2}{\sigma_{\delta\phi_i}^2\! + \Delta^2}\,.
\end{aligned}
\end{equation}
The first term is the Occam penalty, while the second term quantifies the improvement in the fit, which is now more appropriately weighted by the relative widths of the prior and the likelihood.
In the broad-prior limit $\Delta\gg\sigma_{\delta\phi_i}$, this expression reduces to the usual Eq.~\eqref{eq:bayesflatprior}, but with an effective uniform prior width of $\sqrt{2\pi}\Delta$. In the opposite limit $\Delta\ll\sigma_{\delta\phi_i}$, the log Bayes factor approaches zero, correctly reflecting the fact that the event is uninformative and cannot meaningfully distinguish between the two hypotheses. %

Assuming the noise to be uncorrelated among different detectors, the expressions in this section can be readily generalized to network quantities by replacing \ac{SNR} and Fisher matrices with sums of $N_{\rm det}$ detector contributions:
\begin{equation}
\mathrm{SNR}^2 = \sum_{j=1}^{N_{\rm det}}\mathrm{SNR}^2_j\,, \qquad
\Gamma = \sum_{j=1}^{N_{\rm det}} \Gamma_j\,.
\label{eq:detenet}
\end{equation}
We calculate all \acp{SNR}, Fisher and covariance matrices using the \texttt{gwfast} package~\cite{Iacovelli:2022mbg}. 

We deem an event to be detectable if its network SNR $>$ 10. To ensure reliability and physical relevance of the resulting constraints, we impose two additional selection criteria on the events we analyze. %
First, we require the numerical inversion error of the Fisher matrix to be below $5\,\%$, following Ref.~\cite{Iacovelli:2022bbs}. Second, we retain only events for which the inspiral is at least partially within each detector's sensitivity band, requiring that $f_{\rm ins} \geq f_{\rm low}$, where  $(1+z)Mf_{\rm ins} = 0.018$ marks the end of the inspiral region in the \texttt{IMRPhenomD} waveform model~\cite{Khan:2015jqa}. For events whose inspiral lies entirely below the low-frequency cutoff, constraints on the deviation parameter arise solely through the coefficients enforcing continuity between the inspiral and later phases of the waveform, rather than from a direct measurement of the modified inspiral phase. A more stringent criterion could be imposed by requiring a minimum inspiral \ac{SNR}, ensuring that the inspiral contributes appreciably to the observed signal. However, such cut does not qualitatively affect our results for a catalog of $\mathcal{O}(10^4)$ events~\cite{Begnoni:2025mtz}. Overall, these additional selection criteria retain approximately $\sim$99 \% of detected events in most network configurations, and at least $\gtrsim97 \%$ in all cases.

\subsection{Population-level constraints}
\label{subsec: population-level constraints}
The marginalized uncertainty $\sigma_{\delta\phi_i}$ quantifies the bounds from a single event on a given \ac{PN} deviation. To combine information across a catalog, we consider three different assumptions about how the deviation parameters are distributed among events: a common value, independent values, and values drawn from a population distribution~\cite{Zimmerman:2019wzo}. Hereafter, we suppress the \ac{PN}-order index $i$ and denote the marginalized uncertainty for event $k$ by $\sigma_k\equiv\sigma_{\delta\phi, k}$. 

\paragraph{Common deviation across events.} 
We first assume that the same deviation parameter applies to all $N_{\rm obs}$ detected events. 
The joint likelihood for the whole catalog is then the product  of the single-event likelihoods,
\begin{equation}\label{eq:lik_same}
    \begin{aligned}
    \mathcal{L}(d\,|\,\delta\phi)&\propto\prod_{k=1}^{N_{\rm{obs}}}\mathcal{L}_k(d\,|\,\delta\phi)\\
    &\propto\exp\left[-\frac{(\delta\phi - \delta\phi^{\rm ML,\ same})^2}{2(\sigma^{\rm same}_{\delta\phi})^2}\right]\,,
\end{aligned}
\end{equation}
with
\begin{align}
    \delta\phi^{\rm ML,\ same} &= (\sigma^{\rm same}_{\delta \phi})^2\sum_{k=1}^{N_{\rm obs}}\frac{\delta \phi^{\rm ML}_{k}}{\sigma_k^2}\,, \\
    \label{eq:sigma_same}
    \sigma^{\rm same}_{\delta\phi} &= \left(\sum_{k=1}^{N_{\rm obs}}\sigma_k^{-2}\right)^{-1/2}\,.
\end{align}
Thus, the catalog constraint is obtained by adding the inverse variances of individual measurements. 

\paragraph{Independent deviations across events.}
At the opposite extreme, each event is allowed to have its own deviation parameter, and the deviation parameters are uncorrelated with each other for different events.
In this regime, the most useful catalog-level quantity to compute is the Bayes factor, which factorizes into the product of the individual-event Bayes factors~\cite{Zimmerman:2019wzo} %
\begin{equation}\label{eq:bayesfactcat}
    \begin{aligned}
    \log\mathcal{B}_{\rm cat}\!=\!\! \sum_{k=1}^{N_{\rm obs}}\log\mathcal{B}_k\!= &\!-\frac{1}{2}\!\sum_{k=1}^{N_{\rm obs}}\log\left(1+\frac{\Delta^2}{\sigma_k^2}\right) \\ 
    &+\!\frac{1}{2}\!\sum_{k=1}^{N_{\rm obs}}\left(\frac{\delta\phi_k^{\rm ML}}{\sigma_k}\right)^2\frac{\Delta^2}{\sigma_k^2 + \Delta^2}\,.
\end{aligned}
\end{equation}
Under our assumptions, $\delta\phi_k^{\rm ML}$ is normally distributed with standard deviation $\sigma_k$, meaning that the ratio $(\delta\phi_k^{\rm ML}/\sigma_k)^2$ follows a chi-squared distribution $\sim\chi_1^2$. The expectation value of the catalog-level log Bayes factor is thus
\begin{equation}
\label{eq:expbayes}
    \mathbb{E}[\log\mathcal{B}_{\rm cat}] \!=\!-\frac{1}{2}\!\sum_{k=1}^{N_{\rm obs}}\left[\log\left(1+\frac{\Delta^2}{\sigma_k^2}\right) - \frac{\Delta^2}{\sigma_k^2 + \Delta^2}\right]\,.
\end{equation}
From the inequality $\log(1+x) \geq x/(1+x) $ for $x\geq0$, it follows that the expectation value is negative for any choice of $\Delta$ and distribution of $\sigma_k$, always favoring the \ac{GR} hypothesis. This would not hold in general for the catalog-level Bayes factor obtained from Eq.~\eqref{eq:bayesflatprior}, which can incorrectly favor the non-\ac{GR} hypothesis if a sufficiently large fraction of events violate the broad-prior assumption.

\paragraph{Deviation parameters drawn from a common distribution.}
The two approaches previously described are limit-cases where either the deviation is identical for every event, or the individual deviations are a priori uncorrelated. A more general case is one where the deviations are drawn from a population distribution $\pi(\vec{\lambda}|\,\vec{\Lambda})$, whose hyperparameters $\vec{\Lambda}$ can then be inferred hierarchically~\cite{Zimmerman:2019wzo,Isi:2019asy}. %

The likelihood of observing the data $\{d_k\}_{k=1}^{N_{\rm obs}}$ given the hyperparameters $\vec{\Lambda}$ is~\cite{Mandel:2018mve}
\begin{align}
\label{eq:full_hierarchical_posterior}
    p(\{d_k\}\,|\,\vec{\Lambda}) = \prod_{k=1}^{N_{\rm obs}} \frac{\int\mathcal{L}(d_k\,|\,\vec{\lambda})\pi(\vec{\lambda}\,|\,\vec{\Lambda})\,\rm{d}\delta\phi}{\alpha(\vec{\Lambda})}\,,
\end{align}
where $\alpha(\vec{\Lambda})$ is the selection-effect term 
\begin{align}
    \alpha(\vec{\Lambda}) = \int p_{\rm det}(\vec{\lambda})\pi(\vec{\lambda}\,|\,\vec{\Lambda})\,\rm{d}\vec{\lambda}\,,
\end{align}
and $p_{\rm det}(\vec{\lambda})$ is the probability of detecting an event with parameters $\vec{\lambda}$.

In general, $\pi(\vec{\lambda}\,|\,\vec{\Lambda})$ describes the joint distribution of both the \ac{GR} parameters and the deviation $\delta\phi$. For simplicity, we assume that the distribution of the deviations $\pi(\delta\phi\,|\,\vec{\Lambda})$ is uncorrelated with the distribution of \ac{GR} parameters, and that the latter is perfectly known. In our forecast, the detection probability is a step function at the optimal \ac{SNR} threshold of $10$. 
Since the deviation parameter $\delta\phi$ only enters the waveform phase, it does not affect the optimal SNR, and thus detectability. The selection-effect term then does not depend on the hyperparameters describing the deviations, and can be treated as a constant normalization factor in the hierarchical likelihood. Similar approximations are standard assumptions in flagship \ac{LVK} analyses~\cite{LIGOScientific:2026fcf,LIGOScientific:2026oim}, although their possible impact is under active investigation~\cite{Payne:2023kwj,Magee:2023muf,Gupta:2024gun}.

Following Refs.~\cite{Isi:2019asy,LIGOScientific:2026oim}, we model the population distribution of deviations as a Gaussian $\pi(\delta\phi|\vec{\Lambda})= \mathcal{N}(\delta\phi;\,\mu,\sigma_{\rm pop}^2)$, and infer the hyperparameters $\vec{\Lambda}=\{\mu,\sigma_{\rm pop}\}$. Even if the true population were not to be Gaussian, this model would still allow to asymptotically constrain its first two moments~\cite{Isi:2019asy}.%

With these assumptions, substituting the marginalized single-event Fisher likelihood of Eq.~\eqref{eq:marginalfisherlike} into %
Eq.~\eqref{eq:full_hierarchical_posterior} reduces the integral to a convolution of two Gaussians, and the population likelihood becomes
\begin{equation}\label{eq:hyperlikelihood}
    \begin{aligned}
    p\bigl(\{d_k\}\,|\,\mu,\sigma_{\rm pop}\bigr) \propto
    \prod_{k=1}^{N_{\rm obs}}
    &\frac{1}{\sqrt{2\pi\left(\sigma_k^2+\sigma_{\rm pop}^2\right)}}\,\times \\
    &\times\: \exp\!\left[-\frac{\left(\delta\phi_k^{\rm ML}-\mu\right)^2}{2\left(\sigma_k^2+\sigma_{\rm pop}^2\right)}\right]\,.
\end{aligned}
\end{equation}

We note that the hierarchical framework encompasses the two limiting catalog-combination prescriptions discussed above. In the limit $\sigma_{\rm pop}\to0$, the population distribution becomes $\phi(\delta\phi\,|\,\vec{\Lambda}) = \delta(\delta\phi-\mu)$, where $\delta$ is the Dirac delta distribution. All events then share a common deviation $\mu$, and ~\eqref{eq:hyperlikelihood} correctly reduces to the product of single-event likelihoods of Eq.~\eqref{eq:lik_same}. Conversely, fixing the population distribution to the prior introduced for the Bayes factor in Sec.~\ref{subsec:single_event_constraints} $\pi(\delta\phi)=\mathcal{N}(\delta\phi;0,\Delta^2)$ without inferring its hyperparameters allows independent deviations across events. The corresponding catalog Bayes factor then factorizes into the product of Eq.~\eqref{eq:bayesfactcat}.

Since we assume \ac{GR} is correct, the true values of the hyperparameters are $\mu=0$ and $\sigma_{\rm pop}=0$. We sample the hyperposterior on $(\mu,\sigma_{\rm pop})$ with uniform priors scaled to the catalog-level constraint of Eq.~\eqref{eq:lik_same} for each network:
\begin{equation}
    \mu \in \bigl[-K\sigma^{\rm same}_{\delta\phi},\,K\sigma^{\rm same}_{\delta\phi}\bigr]\,,
    \quad
    \sigma_{\rm pop} \in \bigl[0,\,K\sigma^{\rm same}_{\delta\phi}\bigr]\,,
\end{equation}
with $K=50$. We have verified that the results are insensitive to the choice of $K$ as long as the priors are broad enough. 
The inferred distribution of deviations can be obtained from the population-predictive distribution~\cite{Isi:2019asy,Begnoni:2025mtz}
\begin{equation}
\label{eq:pop_predictive}
\begin{aligned}
    p\bigl(\delta\phi\,|\,\{d_k\}\bigr) = \int \mathcal{N}\bigl(\delta\phi\,;\,\vec{\Lambda}\bigr)\,
    p\bigl(\vec{\Lambda}\,|\,\{d_k\}\bigr)\,\mathrm{d}\vec{\Lambda}\,,
\end{aligned}
\end{equation}
from which we report the 90\% upper bound on $|\delta\phi|$.

\section{Astrophysical population and detector networks}
\label{sec:population and networks}

We consider a simulated \ac{BBH} catalog and a set of detector networks consistent with those adopted by the \ac{CE} \ac{STM} study~\cite{CESTM}, as described below.

\subsection{Astrophysical population}

We construct a one-year catalog of compact-binary mergers using astrophysical population models informed by \ac{LVK} observations.
The component-mass distributions of all stellar-origin compact binaries (\acp{BBH}, \acp{BNS}, and \acp{NSBH}) are modeled jointly via the \textsc{FullPop-4.0} model from the GWTC-4 population analysis~\cite{LIGOScientific:2025pvj}, with all the hyperparameters set to their inferred maximum-posterior values. 
To model the redshift distribution, we assume that the compact-binary formation rate traces the Madau-Dickinson \ac{SFR}~\cite{Madau:2014bja} 
\begin{equation}
    R_f(z) \propto \frac{(1+z)^\gamma}{1 + \left(\frac{1+z}{1+z_p} \right)^\kappa}\,,
    \label{eq:sfr}
\end{equation}
which we then convolve with a $p(t_d)\propto 1/t_d$ time-delay distribution between binary formation and merger~\cite{Fishbach:2021mhp}. %
The resulting merger rate density is
\begin{equation}
    R_m(z) = \int_{t_{\rm min}}^{t_{\rm max}}R_f(z_f)p(t_d)\,{\rm d}t_d\,,
\end{equation}
where $t_d$ is the delay time and $z_f=z[t(z)-t_d]$ is the formation redshift of a binary merging at redshift $z$, where $t(z)$ is the cosmic time. We fix the \ac{SFR} shape parameters to $z_p=1.9$, $\gamma=2.7$, and $\kappa=5.6$~\cite{Gupta:2023lga}. The normalization is chosen so that the total local merger rate density of all compact-binary systems $R_m(z=0)=130\,\rm{Gpc^{-3}\,yr^{-1}}$, matching the median local rate inferred with the \textsc{FullPop-4.0} model in the GWTC-4 study~\cite{LIGOScientific:2025pvj}. 

After sampling the component masses and redshifts of the compact-binary population, we classify each system as either a \ac{BBH}, \ac{NSBH} or \ac{BNS} according to whether its component masses exceed the maximum \ac{NS} mass allowed by the \texttt{SHF\_0} equation of state, $m_{\rm NS}^{\rm max}=2.06\,\rm{M_\odot}$~\cite{Steiner:2012rk}. In this study, we restrict our analysis only to the \acp{BBH} population. 

For the \ac{BBH} spins, we adopt the \textsc{Gaussian Component Spins} model from the GWTC-4 analysis~\cite{LIGOScientific:2025pvj}, again fixing its hyperparameters to the inferred maximum-posterior values. Although the population model describes the full three-dimensional spin distribution, the waveform models employed in this study assume spins aligned or antialigned with the orbital angular momentum. Hence, we retain only the components parallel to the orbital angular momentum $\chi_{1,z}$ and $\chi_{2,z}$, neglecting the effects of spin precession. 

We assume isotropic distributions for the sky positions and orbital orientations of the binaries. The coalescence phase is drawn uniformly from $[0,2\pi)$, and the coalescence time is sampled uniformly over the one-year observation period. 

\subsection{Detector networks}

\begin{figure*}[tbp]
    \includegraphics[width=\textwidth]{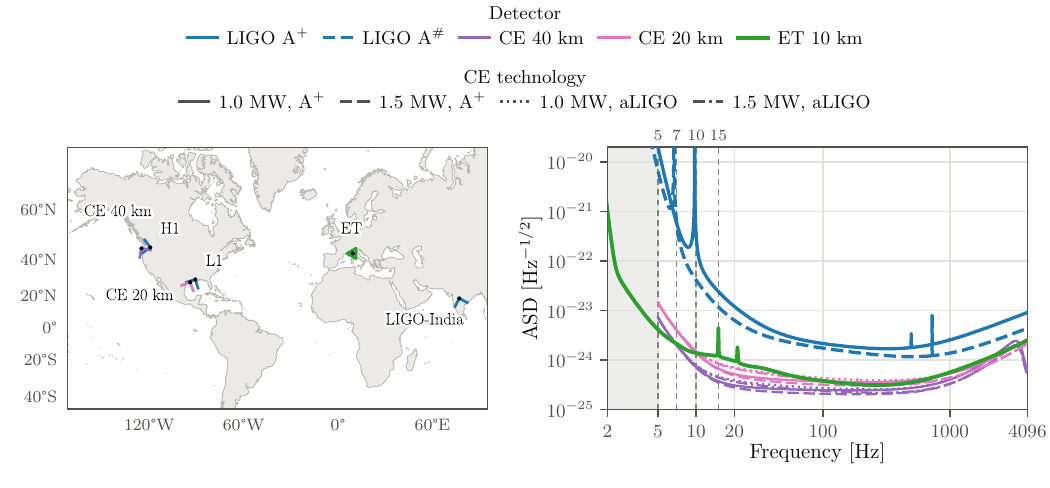}
    \caption{Map of the locations (left panel) and noise \acp{ASD} (right panel) for the detector configurations considered in this study.}
    \label{fig:detectors_map_asd}
\end{figure*}

We investigate the capabilities of different networks, which are combinations of the following \ac{GW} observatories. The \ac{ASD} and location of all the detectors is shown in Fig.~\ref{fig:detectors_map_asd}.

\begin{itemize}
    \item \emph{Cosmic Explorer}. We consider \ac{CE} interferometers with arm lengths of 40 km (CE40) and 20 km (CE20), respectively. Their locations and orientations correspond to the fiducial sites of Ref.~\cite{Gupta:2023lga}. 
    
    To assess the impact of instrumental design choices on the scientific performance of \ac{CE}, we consider four different \acp{PSD} for each interferometer, obtained by varying two independent parameters: (i) the circulating optical power in the arm cavities, which can take values of $1.0\,\rm{MWs}$ or $1.5\,\rm{MWs}$, and (ii) the mirror-coating technology, corresponding to either the Advanced LIGO (aLIGO) or the $\rm{A}^+$ design. Among these configurations, the $(1.5\,\rm{MWs},\,\rm{A}^+)$ combination maximizes the sensitivity, while the $(1.0\,\rm{MWs},\,\rm{aLIGO})$ combination minimizes developmental risk. The \acp{PSD} curves for all of these design choices are publicly available through the \href{https://github.com/koustavchandra/gwforge}{\texttt{gwforge}} package~\cite{Chandra:2024dhf}.

    The low-frequency sensitivity of the detectors is particularly important for inspiral tests of \ac{GR}, especially for deviations entering at negative \ac{PN} orders. Previous studies have commonly adopted a low-frequency cutoff $f_{\rm low}=5\,\rm{Hz}$ for \ac{CE}~\cite{Borhanian:2022czq,Gupta:2023lga}. However, achieving this sensitivity may be challenging, depending on the adopted technologies and the extent to which low-frequency noise sources, particularly Newtonian noise, can be mitigated~\cite{Janssens:2024jln}. To account for these uncertainties, and consistently with the \ac{STM} study~\cite{CESTM}, we consider three alternative low-frequency cutoffs: $f_{\rm low}=7$, $10$ and $15\,\rm{Hz}$.

    \item{\emph{Einstein Telescope}.} The final site and detector configuration of \ac{ET} are still under evaluation~\cite{Branchesi:2023mws}. We adopt a triangular geometry featuring three nested detectors with $60^\circ$ aperture and 10-km arm length, located at a fiducial site in the Mediterranean Sea. We adopt the same \ac{PSD} as in Ref.~\cite{Branchesi:2023mws} for this configuration, and set the low-frequency cutoff at $f_{\rm low}=5\,\rm{Hz}$. 

    \item{\emph{LIGO observatories}}. We consider three LIGO interferometers at the locations of LIGO Hanford (LH), LIGO Livingston (LL), and LIGO India (LI). For all three detectors, we assume the $\rm{A}^+$ design sensitivity and set a low-frequency cutoff of $f_{\rm low}=10\,\rm{Hz}$.
    
\end{itemize}

In the rest of the study, we explore the impact of different networks and alternative \ac{CE} design choices on the projected constraints on deviations from \ac{GR}. The fiducial network we establish as a baseline consists of a CE40 detector with the most optimistic design choices ($(1.5\,\rm{MWs},\,\rm{A}^+)$, $f_{\rm low}=7\,\rm{Hz}$), ET in its triangular configuration and LI. This combination of detectors correspond to the most recommended network from the MPS AC committee report~\cite{MPSAC:2024}. In Table~\ref{tab:n_detected} we summarize the number of detected BBH systems for all the networks considered in this paper, including variations in the \ac{CE} design and choices of $f_{\rm low}$. The total number of \ac{BBH} events in the 1-year catalog is 34166.

{
\setlength{\tabcolsep}{5.3pt}
\begin{table}[t]
\caption{Number of detected BBH events in one year (SNR$>10$). For the CE40--CE20--LI networks, which vary the CE laser power and coating, we give $N_{\rm det}$ for three CE low-frequency cutoffs $f_{\rm low}$. The networks including ET$\Delta$ use $f_{\rm low}=7$\,Hz for CE, and the LIGO A$^{+}$ network uses $f_{\rm low}=10$\,Hz.}
\label{tab:n_detected}
\begin{tabular}{l c c c}
\toprule
Network & \multicolumn{3}{c}{$N_{\rm det}$} \\ \midrule
CE40--CE20--ET$\Delta$ (1.5~MW, A$^{+}$) & \multicolumn{3}{c}{32744} \\
CE40 (1.5~MW, A$^{+}$)--ET$\Delta$--LI   & \multicolumn{3}{c}{31855} \\ \midrule
 & \multicolumn{3}{c}{$f_{\rm low}$ [Hz]} \\ \cmidrule{2-4}
CE40--CE20--LI & 7 & 10 & 15 \\ \midrule
\quad 1.5~MW, A$^{+}$  & 31381 & 31247 & 30501 \\
\quad 1.5~MW, aLIGO & 29699 & 29399 & 28244 \\
\quad 1.0~MW, A$^{+}$  & 30709 & 30501 & 29586 \\
\quad 1.0~MW, aLIGO & 29105 & 28742 & 27347 \\ \midrule
LH--LL--LI (A$^{+}$) & \multicolumn{3}{c}{1355} \\
\bottomrule
\end{tabular}
\end{table}
}
\section{Results} 
\label{sec:results}
\begin{figure*}[t]
\includegraphics[width=\textwidth]{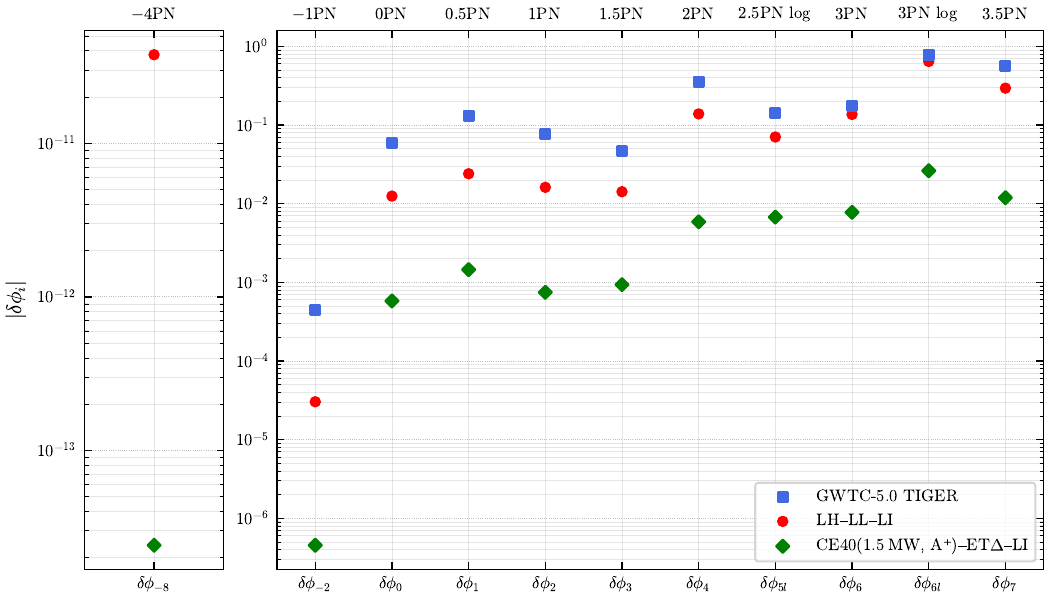}
    \caption{90\% upper limits on the absolute value of the \ac{PN} deviation $|\delta \phi_i|$ parameters for different \ac{PN} orders. Blue squares denote the GWTC-5.0 hierarchical-inference constraints obtained with the \ac{TIGER} analysis and the \texttt{IMRPhenomXPHM\_SpinTaylor} waveform model. Red circles and green diamonds show our forecasts for one year of observation with the LH--LL--LI (A$^{+}$) and CE40--ET$\Delta$--LI ($1.5\,\rm{MWs},\rm{A}^+$) networks, respectively. We adopt $f_{\rm low}=7\,\rm{Hz}$ for CE. The forecasts assume the \ac{BBH} population described in Sec. \ref{sec:population and networks}, and are obtained with the \texttt{IMRPhenomD} waveform model.}
    \label{fig:gwtc5_comparison}
\end{figure*}
Our main results are summarized in Fig.~\ref{fig:gwtc5_comparison}, where we compare the bounds on \ac{PN} phase deviation parameters obtained from one year of \ac{BBH} observations with our fiducial \ac{XG} network (CE40--ET$\Delta$--LI) and with a network of LIGO observatories at A$^{+}$ sensitivity (LH--LL--LI), against the current GWTC-5.0 constraints~\cite{LIGOScientific:2026oim}. The bounds on $\delta\phi_i$ are computed with Eq.~\eqref{eq:pop_predictive} after performing hierarchical inference on our entire \ac{BBH} catalog. We find that the \ac{XG} network improves the current constraints by about $\sim$1.5--3 orders of magnitude, depending on the \ac{PN} order. The improvements are more significant for lower and negative \ac{PN} orders because of the better sensitivity at low frequencies. The upgraded LIGO network performs similarly to the current one for high-\ac{PN} orders, but it provides remarkable improvements at low-\ac{PN} orders, with a gain of about an order of magnitude at $-1$\ac{PN}. 

In the rest of this section, we examine these results in greater detail. We first discuss single-event uncertainties and their dependence on \ac{SNR} and binary mass. We then combine single-event constraints using the three approaches introduced Sec.~\ref{subsec: population-level constraints}, %
and use these results to compare detector networks and assess the influence of \ac{CE} design choices. Finally, we map the agnostic constraints into bounds on parameters of specific modified theories of gravity. %
We restrict our attention to the \ac{PN} deviations that can be mapped to the theories considered below. Unless otherwise stated, all catalog-level constraints apply the selection criteria described in Sec.~\ref{sec:methods}. The results presented here are obtained with the \texttt{IMRPhenomD} waveform model. In Appendix~\ref{sec:appendixhm} we discuss the impact of including higher-order modes. 

\subsection{Single-event constraints}

\begin{figure*}[t]
    \includegraphics[width=\textwidth]{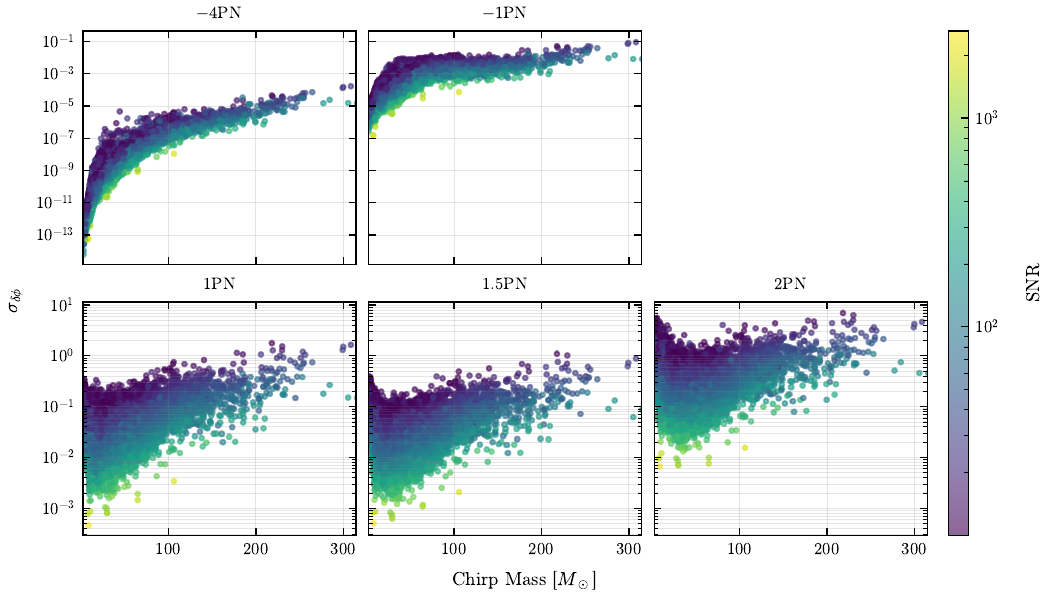}
    \caption{Single-event uncertainties $\sigma_{\delta\phi}$ as a function of detector-frame chirp mass for the reference network CE40--ET$\Delta$--LI. 
    Each panel corresponds to a phase deviation parameter at different \ac{PN} order. The points are colored according to the event's network \ac{SNR}, with lighter colors corresponding to louder events.}
    \label{fig:constraints_scatter_5a}
\end{figure*}

In Fig.~\ref{fig:constraints_scatter_5a} we show the marginalized single-event uncertainties $\sigma_{\delta\phi_i}$ for our reference network CE40--ET$\Delta$--LI as functions of detector-frame chirp mass and \ac{SNR}.
The qualitative behavior can be understood from the approximate scaling~\cite{Perkins:2020tra}
\begin{equation}
    \sigma_{\delta \phi_i} \propto \frac{1}{\rm{SNR}} (\pi \mathcal{M}_z \bar{f})^{\frac{5-i}{3}}\,,
    \label{eq:sigma_scaling}
\end{equation}
where $\bar{f}$ is the characteristic frequency where most \ac{SNR} accumulates. This scaling suppresses factors depending on the mass ratio and normalization of the \ac{PN} coefficients, neglects correlations between $\delta \phi_i$ and the \ac{GR} parameters, and is intended as a qualitative guide for the \ac{PN} orders considered here ($i\leq 4$). %

As expected, louder events generally yield tighter bounds at all \ac{PN} orders. At negative \ac{PN} orders, the large exponent $(5-i)/3$ leads to a strong dependence on the chirp mass: lower-mass binaries accumulate more inspiral cycles in band and achieve better constraints. At positive \ac{PN} orders, the mass dependence is weaker and the \ac{SNR} becomes comparatively more important. The most stringent constraints then come from systems with $\mathcal{M} \sim 10$--$50\,M_\odot$, for which the detectors are most sensitive, while heavier binaries become less informative as their inspiral moves towards the low-frequency edge of the sensitivity band.

The same scaling explains much of the variation among single-event uncertainties. Over the approximately $\sim$2 decades in chirp mass covered by our catalog, the mass-dependent factor in Eq.~\eqref{eq:sigma_scaling} spans roughly $2(5-i)/3$ orders of magnitude: about $\sim$9 at $-4$PN, $\sim$5 at $-1$PN, and $\lesssim$2 for positive \ac{PN} orders. Together with the spread in \ac{SNR}, this is consistent with the approximately $\sim$10, $\sim$6 and $\sim$3 orders-of-magnitude ranges in the corresponding uncertainties shown in Fig.~\ref{fig:constraints_scatter_5a}.

The exceptionally small uncertainties at $-4$PN can easily lead to ill-conditioned Fisher matrices. To improve numerical stability in this case, we bring the matrix elements to comparable magnitudes by transforming each Fisher matrix to a rescaled parameter basis. We introduce $\delta\phi'_{-8} = 10^{6}\,\delta\phi_{-8}$ and use logarithmic coordinates for $\mathcal{M}_z$ and $D_L$. We then invert the transformed matrix and map the resulting covariance matrix back to the original parameters with the appropriate Jacobian. Since the Fisher matrix transforms linearly under this change of coordinates, the transformation preserves the inferred covariance in the original parametrization while reducing round-off errors in the inversion. 

Our results are also broadly consistent with the estimates presented in Fig.~1.1 of the \ac{ET} Blue Book~\cite{ET:2025xjr}, where the authors compare the $90\,\%$ upper bounds on parametrized \ac{PN} phase deviations inferred from GW150914~\cite{LIGOScientific:2016lio} with those expected for a GW150914-like signal observed by a single triangular \ac{ET}. Unlike our Fisher-matrix forecasts, these estimates are obtained through full Bayesian parameter estimation, so they provide an independent benchmark for the expected improvement in single-event constraints with \ac{XG} detectors.

\subsection{Population-level constraints}
\begin{figure*}[t]
    \includegraphics[width=\textwidth]{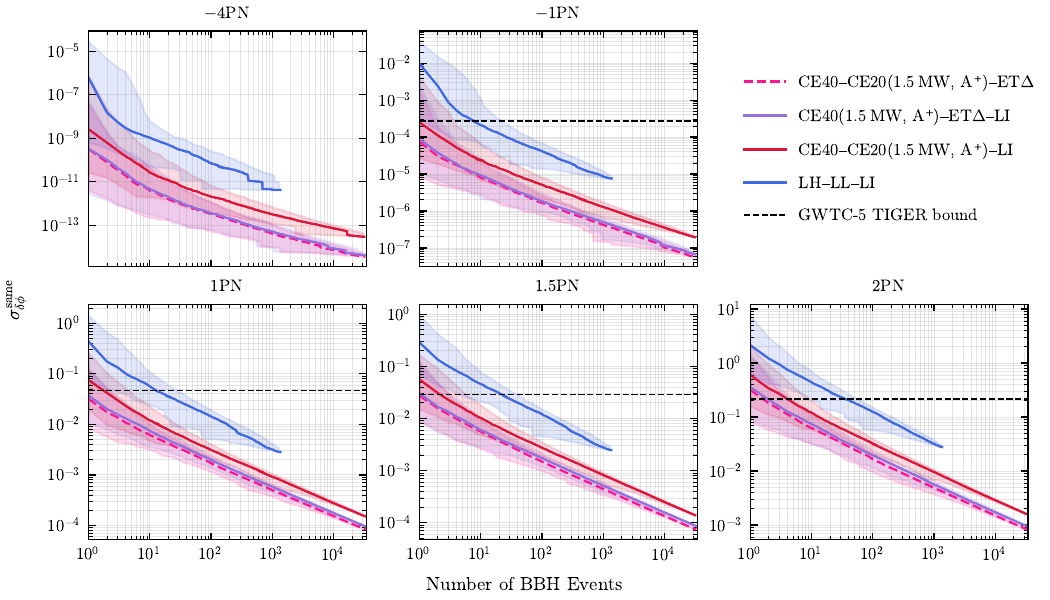}
    \caption{Cumulative constraints $\sigma_{\delta \phi}^{\rm same}$ as functions of number of events for selected detector networks, assuming a common \ac{GR} deviation across events. Solid curves show the medians over $500$ random permutations of each detected catalog, and shaded regions indicate the 5\textsuperscript{th}--95\textsuperscript{th} percentile ranges across permutations. Each panel correspond to a phase deviation at a different \ac{PN} order, while the colors refer to different detector networks. Dashed horizontal black lines show current GWTC-5.0 \ac{TIGER} bounds.}
    \label{fig:constraints_bestnet}
\end{figure*}

To understand how constraints on the deviation parameter accumulate as a function of the number of detected \acp{BBH}, we first assume that the \ac{PN} deviation has the same value for all the events. In this case, the combined uncertainty $\sigma_{\delta \phi}^{\rm same}$ is given by the inverse-variance sum of Eq.~\eqref{eq:sigma_same}. %
In Fig.~\ref{fig:constraints_bestnet}, we show the cumulative constraints as a function of the number of events for selected detector networks. We start by assessing the impact of the number of \ac{XG} observatories in the network, focusing on the presence of \ac{ET} and the number of \ac{CE} interferometers. To isolate these effects from those associated with \ac{CE} design choices, we adopt the most sensitive \ac{CE} configuration, with $1.5\,\mathrm{MW}$ circulating power, $\mathrm{A}^+$ mirror coatings, and a low-frequency cutoff $f_{\rm low}=7\,\mathrm{Hz}$. To produce a forecast that is more robust under the specific realization of our \ac{BBH} sample, for each network we consider $500$ random permutations of our event catalog, computing the median and the $90\,\%$ interval of the cumulative constraints across the permutations. 

For most \ac{PN} orders and all the networks, the cumulative uncertainty quickly approaches the asymptotic scaling $1/\sqrt{N_{\rm obs}}$, as expected. The main exception is the deviation at $-4$PN order, where a relative small subset of informative events dominates the total Fisher information. 
The hierarchy of network performance remains broadly unchanged across \ac{PN} orders, although differences become less pronounced at higher orders. This behavior reflects the frequency dependence of the phase modification: negative \ac{PN} orders accumulate most of the dephasing predominantly during the early inspiral [see Eq.~\eqref{eq:gr_phase}], and thus differences in low-frequency sensitivity of the detectors become more important. 

Relative to the baseline CE40--ET$\Delta$--LI network, we find that:
\begin{itemize}
\item Replacing LI with CE20 to form CE40--CE20--ET$\Delta$ improves the constraints by about $\sim$15--17\% at all \ac{PN} orders, mostly thanks to the higher \ac{SNR} achieved per event.
\item Conversely, replacing ET$\Delta$ with CE20 to form CE40--CE20--LI weakens the constraints by factors of $\sim$7 at $-4$PN, $\sim$3 at $-1$PN, and $\sim$1.6 at $1$, $1.5$ and $2$PN. As expected, the better low-frequency sensitivity of \ac{ET} compared to \ac{CE} matters most for the negative \ac{PN} orders.
\item The LH--LL--LI network only detects $\mathcal{O}(10^3)$ \acp{BBH} in one year, compared to the $\mathcal{O}(10^4)$ observed by networks with \ac{XG} detectors (Table~\ref{tab:n_detected}), leading to weaker catalog constraints. However, even when comparing results for a fixed number of 1000 events in each catalog, the reference \ac{XG} network yields constraints tighter by factors of $\sim$84 at $-4$PN, $\sim$16 at $-1$PN and $\sim$6 at positive PN orders, owing to its higher \acp{SNR} and greater access to the early inspiral.
\end{itemize}
 
The dashed horizontal lines in Fig.~\ref{fig:constraints_bestnet} represent the current GWTC-5.0 constraints~\cite{LIGOScientific:2026oim} assuming a common deviation obtained with the \ac{TIGER} pipeline and \texttt{IMRPhenomXPHM\_SpinTaylor} waveform model, which includes precession and higher modes~\cite{Pratten:2020ceb, Colleoni:2024knd, Roy:2025gzv}.
For networks including both \ac{CE} and \ac{ET}, a few detections are typically sufficient to reach the present constraints at all \ac{PN} orders considered here. In Table~\ref{tab:N_to_reach}, we also report the median number of \ac{BBH} detections required to improve those limits by factors of $10$ and $100$ for our reference network. We find that a tenfold improvement is achieved within few days of observation at all PN orders; a hundredfold improvement requires about a week at $-1$PN order, 3 months at $1$PN order, and about one year of observations at higher PN orders.

{
\setlength{\tabcolsep}{17.5pt}
\begin{table}[t]
\caption{Median number of detections required for the reference CE40--ET$\Delta$--LI network to match the GWTC-5.0 constraints, and to obtain bounds $10$ or $100$ times tighter. The median is taken over $500$ random orderings of the event catalog.}
\label{tab:N_to_reach}
\begin{tabular}{l c c c}
\toprule
PN order & Current & $10\times$ & $100\times$ \\ \midrule
$-1$  & 2 & 14   & 482 \\
$1$   & 3 & 102 & 8382 \\
$1.5$ & 4 & 207 & 17265 \\
$2$   & 6 & 334 & 28400\\
\bottomrule
\end{tabular}
\end{table}
}

\begin{figure}[tbp]
    \includegraphics[width=\columnwidth]{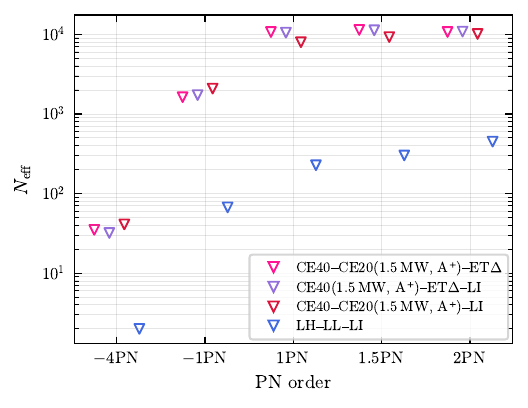}
    \caption{Minimum number of events $N_{\rm eff}$ required to reach $95\,\%$ of the constraint achieved with the entire catalog. Colors indicate the detector networks, and $f_{\rm low}$ is set to $7\,\rm{Hz}$ for the \ac{CE} interferometers.}
    \label{fig:Neff}
\end{figure}

\begin{figure*}[t]
    \includegraphics[width=\textwidth]{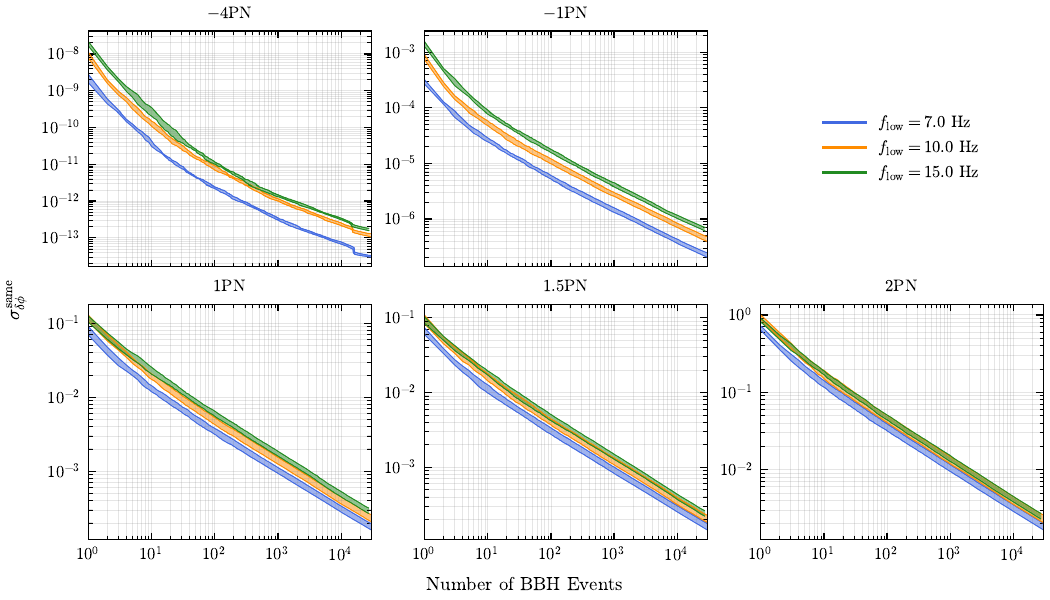}
    \caption{Cumulative constraints $\sigma_{\delta \phi}^{\rm same}$ for CE40--CE20--LI networks with different assumptions about \ac{CE} sensitivity. Colors distinguish the \ac{CE} low-frequency cutoffs $f_{\rm low}=7$, $10$, and $15\,\mathrm{Hz}$, while the LI cutoff is fixed at $10\,\rm{Hz}$. For each cutoff, the shaded envelope spans the variation due to the four combinations of laser power (1.0~MW or 1.5~MW) and mirror coatings (aLIGO or A$^{+}$). Curves represents the median constraints over $500$ catalog orderings.}
    \label{fig:constraints_net1-4}
\end{figure*}

A catalog's constraining power is not only determined by the total number of detections, but also by the single-event posterior widths: a few high-information events can contribute disproportionately. In Fig.~\ref{fig:Neff} we quantify this effect by introducing an effective number of events $N_{\rm eff}$, defined as the minimum number of detections needed to achieve $95\,\%$ of the constraint attained with the entire catalog:
\begin{equation}
    \sigma_{\delta\phi}(N_{\rm eff})\leq\sigma_{\delta\phi}^{\rm same}/0.95\,.
\end{equation} 
Instead of randomizing the ordering of events as in the above analysis, we now rank events from the smallest to largest error $\sigma_{\delta \phi_k}$ before accumulating their information. Consequently, $N_{\rm eff}$ is the smallest number of events that achieve the prescribed threshold, rather than the number expected in a typical observation period. This represents the most optimistic scenario.  
At $-4$PN order, we find that only 30-40 events are sufficient to achieve 95\% of the whole catalog constraint for \ac{XG} detector networks. For the LH--LL--LI network, whose full catalog contains about $\sim 1300$ events, just two detections are required to reach the same \emph{relative} threshold. This does not imply that the upgraded LIGO network is more constraining, as its total catalog uncertainty is substantially larger compared to \ac{XG} networks: $N_{\rm eff}$ is simply a measure of the concentration of information within each catalog, rather than its absolute constraining power. 
At higher \ac{PN} orders, single-event uncertainties span a narrower range, and the catalog information is distributed more evenly across a larger number of detections.

We next investigate the impact of \ac{CE} design choices on the cumulative constraints. To do this, we focus on networks with two \ac{CE} detectors and no \ac{ET} (CE40--CE20--LI), varying the \ac{CE} low-frequency cutoff, circulating optical power, and mirror coatings. We present the results of this comparison in Fig.~\ref{fig:constraints_net1-4}, where different colors corresponds to different values of $f_{\rm low}$. For simplicity, for each color we only show the median constraints over $500$ catalog permutations, while the shaded regions span the variation due to the four different combinations of optical power and coating technology at fixed $f_{\rm low}$. 

\begin{figure*}[t]
    \includegraphics[width=\textwidth]{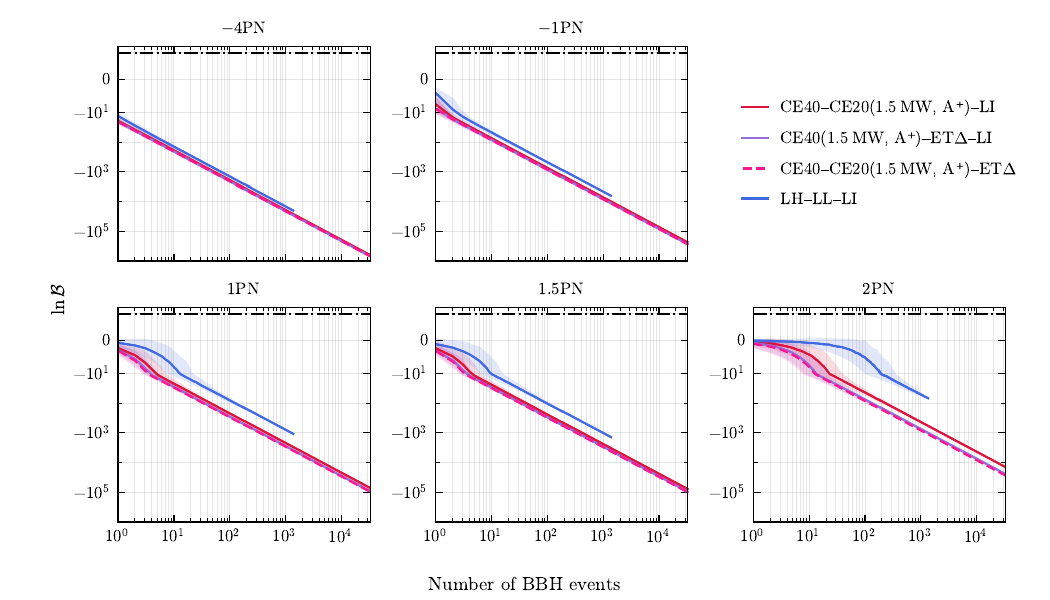}
    \caption{Cumulative log Bayes factors $\ln\mathcal{B}$ in favor of deviations from \ac{GR} assuming independent deviation parameters for different events, as a function of the number of detections. Each panel corresponds to a deviation at a different \ac{PN} order, while the colors denote different detector networks. Single-event Bayes factors are computed assuming a Gaussian prior $\mathcal{N}(0,\Delta^2)$ with $\Delta=1$. Results correspond to one realization of the statistical noise shifts. Negative values favor GR; the vertical axis uses a symmetric-logarithmic scale. The dash-dotted line marks $\ln\mathcal{B}=8$, adopted here as a reference threshold for evidence of a deviation.}
    \label{fig:Bayes_factors_bestnet}
\end{figure*}

We find that the low-frequency cutoff is the dominant design consideration for negative \ac{PN} orders. Lowering $f_{\rm low}$ from 15\,Hz to 7\,Hz tightens the constraints by a factor of $\sim$5--5.5 at $-4$PN, $\sim$3 at $-1$PN, and $\sim$1.3--1.6 at positive PN orders. These improvements depend very weakly on the laser power and mirror coating choices. The lower cutoff increases the number of detections by only $\sim$3\%, meaning that most of the gain comes from the additional inspiral information within individual signals, rather than from catalog growth. The effect is especially pronounced at $-4$PN order, where most of the improvement arises from accessing the frequencies below 10\,Hz. Lowering $f_{\rm low}$ from 15 to 10\,Hz improves the bound by only a factor of $\sim$1.4, whereas going from 10 to 7\,Hz gives an additional factor of $\sim$3.5--4. This reflects once again the steep frequency dependence of the $-4$PN phase modification. %
At $-1$PN, the improvement is distributed more evenly across the band. The corresponding factors are $\sim$1.5 from 15\,Hz to 10\,Hz and $\sim$2 from 10 to 7\,Hz, respectively, with a slightly larger gain between 15\,Hz and 10\,Hz compared to $-4$PN. By contrast, at fixed $f_{\rm low}$ the four laser-power and coating configurations yield differences by factors of only $\sim$1.1--1.3, with the $(1.5\,\rm{MW}, A^{+})$ design consistently giving the tightest constraints at all \ac{PN} orders. For positive \ac{PN} orders instead, the low-frequency cutoff becomes comparatively less important, with the other design choices yielding comparable gains compared to decreasing $f_{\rm low}$. Having determined the degradation in performance when worsening the \ac{CE} design, for the rest of this work we adopt the best possible \ac{CE} configuration, with $(1.5\,\rm{MW}, A^{+})$ and $f_{\rm low}=7$\,Hz.

The common-deviation uncertainties $\sigma_{\delta \phi}^{\rm same}$ quantify the precision with which deviations from \ac{GR} can be constrained, but do not directly measure the evidence for or against \ac{GR}. To assess this, we calculate the cumulative Bayes factor between \ac{GR} and a model with an independent deviation parameter for each event. This approach also allows us to understand whether statistical fluctuations due to detector noise can generate spurious evidence for deviations from \ac{GR}, even when the underlying signals are consistent with the theory. The cumulative Bayes factors are computed using Eq.~\eqref{eq:bayesfactcat} and the Gaussian single-event prior discussed in Sec.~\ref{sec:methods}. Following Ref.~\cite{Moore:2021eok}, we use $\ln\mathcal{B} > 8$ as a reference threshold for evidence in favor of a deviation.

In Fig.~\ref{fig:Bayes_factors_bestnet} we show the results for the same representative networks as in Fig.~\ref{fig:constraints_bestnet}. For simplicity, we only show the median of the log Bayes factor computed across $500$ permutations of our catalog. For all \ac{PN} orders and detector networks, we find that no individual event exceeds the $\ln\mathcal{B} > 8$ threshold, and that the cumulative log Bayes factor becomes increasingly negative as informative detections accumulate, favoring \ac{GR} as expected from Eq.~\eqref{eq:expbayes}. The rate of decline is prior dependent. In the limit $\sigma_k \ll \Delta$, the expected contribution of an event is approximately
\begin{equation}
    \mathbb E\left[\log\mathcal B_k\right]
    \simeq -\ln\left(\frac{\Delta}{\sigma_k}\right)+\frac12\,,
\end{equation}
where the expectation is taken over Gaussian noise realizations. The first term is the Occam penalty associated with the additional deviation parameter, while the second is the average contribution from the noise-induced displacement of its maximum likelihood estimate. When the typical per-event information gain is similar across successive detections, the log Bayes factor thus decreases approximately linearly with the catalog size. On the other hand, if a significant fraction of events have $\sigma_k \gtrsim \Delta$, the two hypotheses make nearly indistinguishable predictions, and the log Bayes factor remains close to zero. This behavior is most apparent at $2$PN for the LH--LL--LI network, where the log Bayes factor initially stays close to zero, then starts to decline linearly as more informative events are added. The absence of spurious evidence for non-\ac{GR} effects, as well as the qualitative scaling with the number of events in this idealized analysis, provides a useful benchmark against which the impact of waveform modeling systematics can be tested.  

\begin{figure*}[t]
    \includegraphics[width=\textwidth]{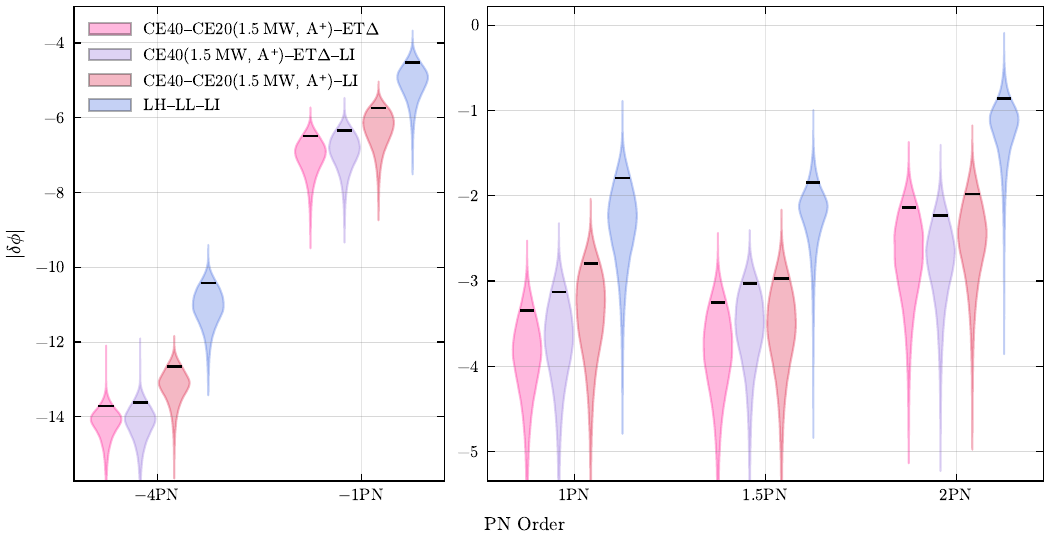}
   \caption{Population-predictive distributions of the absolute deviation $|\delta\phi|$ obtained from the hierarchical analysis, for one year of observation and one realization of statistical noise, assuming a Gaussian population of event-level deviations. Each violin corresponds to a detector network (colors) and \ac{PN} order, while black horizontal marks indicate the 90\% upper limits. The vertical axis is logarithmic, and the left (right) panel shows the \ac{PN} orders giving tighter (weaker) constraints.} 
    \label{fig:inference_sigma}
\end{figure*}

For \ac{XG} networks, the total $\log\mathcal{B}$ for the whole catalog ranges from $\sim\!-10^{6}$ at $-4$PN to $\sim\!-10^{4}$ at $2$PN. These values span a substantially smaller range than the corresponding single-event uncertainties, because the latter enter $\log\mathcal{B}$ logarithmically. Their absolute magnitudes also depend on the choice of prior width relative to the normalization of each $\delta\phi_i$. Since we adopt the same width $\Delta$ for every \ac{PN} order, differences between \ac{PN} orders should not be interpreted as rankings of intrinsic constraining power. Rather, they measure the evidence against deviation from \ac{GR} of the assumed prior scale, and quantify how information accumulates across a given catalog. Comparisons of the cumulative log Bayes factors between different detector networks at a given \ac{PN} order are instead meaningful. 

Finally, we relax the assumptions of common or independent deviations across events, and instead model the deviations as draws from a Gaussian population with mean $\mu$ and standard deviation $\sigma_{\rm pop}$. We infer these parameters hierachically, and construct the population-predictive distribution with Eq.~\eqref{eq:pop_predictive}. We find that the inferred posteriors on $\mu$ and $\sigma_{\rm pop}$ are always consistent with zero, as expected for a \ac{GR} injection. In Fig.~\ref{fig:inference_sigma} we show the resulting population-predictive distributions of $|\delta\phi|$ and their $90\,\%$ upper limits, once again for the same representative networks shown in Fig.~\ref{fig:constraints_bestnet}. Their dependence on \ac{PN} order and network configuration broadly follows the common-deviation results, as expected when injecting all the events with zero deviation, which is consistent with the common-deviation assumption. 

The results show in Fig.~\ref{fig:inference_sigma} include noise-induced shifts in the individual-event maximum likelihood estimates $\delta \phi^{\rm ML}_k = \Delta \delta \phi_k^{\rm stat}$. 
Compared with setting every estimate exactly to zero, we have verified that including this scatter widens the hierarchical bounds by factors of $\sim$1.5--2.5 for the LH--LL--LI network and $\sim$2--5 for \ac{XG} networks, with the largest differences occurring at the positive \ac{PN} orders. This behavior is expected, since the noise fluctuation of each event is drawn on the scale of its corresponding Fisher uncertainty $\sigma_k$~\cite{Vallisneri:2007ev}. The hierarchical analysis must distinguish genuine population scatter $\sigma_{\rm pop}$ from the spread produced by measurement noise. 
In the zero-noise case, this spread vanishes, and the catalog constraints shrinks faster with growing number of events. When including noise fluctuations, the inferred posteriors are more impacted when a larger fraction of the events contributes comparably to the total information, which is the case for \ac{XG} networks and positive \ac{PN} orders.

{
\setlength{\tabcolsep}{6.6pt}
\begin{table*}[t]
\caption{Modified theories of gravity considered in this work, the PN order of their leading \ac{GW} phase correction, the parameter constrained, and the best existing bounds. The quoted confidence or credibility levels and physical assumptions differ among references, as indicated in the entries and footnotes; hence, not all values are directly comparable.}
\label{t:theories summary}
\begin{tabular}{l l l l}
\toprule
PN order & Theory & Parameter & Current bound \\ \midrule
$-4$ & Time-varying $G$ & $|\dot{G}/G|\,[\mathrm{yr}^{-1}]$ & $(-5.0\pm 9.6)\times10^{-15}$ (lunar laser ranging)~\cite{Biskupek:2020fem} \\
$-4$ & BH evaporation & $\dot{M}_{\rm BH}\,[M_\odot\,\mathrm{yr}^{-1}]$ & --\footnote{No direct bound; the evaporation rate depends on the \ac{BH} mass.} \\
$-1$ & Generic dipole radiation & $\delta\dot{E}$ & $|\delta\phi_{-2}| \lesssim 2.6\times10^{-10}$ (binary pulsars)\footnote{Constrains dipole radiation from \acp{NS}.}~\cite{Kramer:2021jcw, LIGOScientific:2026fcf} \\
$-1$ & Einstein-dilaton-Gauss-Bonnet & $\sqrt{\alpha_{\rm EdGB}}\,[\mathrm{km}]$ & 1.08 (GW230518\_125908)~\cite{LIGOScientific:2026fcf} \footnote{Likely NSBH; assumes the \ac{NS} has no scalar charge.}, $\lesssim 0.26$ (GW230529)\footnote{From a \ac{NSBH} merger; assumes the \ac{NS} has no scalar charge.}~\cite{Gao:2024rel}\\
$1$ & Massive graviton & $m_g\,[\mathrm{eV}]$ & $\leq 1.92\times10^{-23}$ (GWTC-4.0)~\cite{LIGOScientific:2026fcf} \\
 & & & $\leq 1.01\times10^{-24}$ (planetary ephemerides)\footnote{99.7\% confidence level.}~\cite{Mariani:2023ubf} \\
$2$ & Dynamical Chern-Simons & $\sqrt{\alpha_{\rm dCS}}\,[\mathrm{km}]$ & $< 8.5$ (\acp{NS})\footnote{Combines X-ray and GW observations of \acp{NS}.}~\cite{Silva:2020acr} \\
$2$ & Noncommutative gravity & $\sqrt{\Lambda}$ & $< 0.46$ (GW190814)\footnote{95\% credible level; assumes $\hat{L}\cdot\theta = 1$.}~\cite{Song:2025dbf} \\
\bottomrule
\end{tabular}
\end{table*}
}

We now return to Fig.~\ref{fig:gwtc5_comparison}, where we compare our hierarchical forecasts with GWTC-5.0 \ac{TIGER} results~\cite{LIGOScientific:2026oim}, and discuss the caveats in greater detail. Although both analyses report population-level upper limits on parametrized phase deviations, their implementations differ in several aspects. The GWTC-5.0 \ac{TIGER} analysis uses the \texttt{IMRPhenomXPHM\_SpinTaylor} waveform model~\cite{Pratten:2020ceb, Colleoni:2024knd, Roy:2025gzv} and modifies only the nonspinning contribution to the inspiral \ac{PN} coefficients, whereas our \texttt{IMRPhenomD} implementation modifies the full coefficient. Furthermore, their model accounts for the contribution of higher-order harmonics and spin precession, while our analysis assumes aligned spins and considers only the fundamental mode.
Furthermore, the \ac{LVK} constraints are obtained from full Bayesian single-event parameter estimation with explicit (broad) priors on $\delta \phi_i$, while we employ a Fisher-matrix approximation without imposing single-event priors. The event-selection criteria also differ. The \ac{TIGER} analysis requires an inspiral \ac{SNR} of at least $15$, defining the inspiral up to the frequency associated with the minimum-energy circular orbit (MECO) of the fundamental mode. We instead require a network \ac{SNR} of at least $10$ for the whole signal, and impose that at least part of the inspiral lies in band ($f_{\rm ins}\geq f_{\rm min}$), with the \texttt{IMRPhenomD} inspiral ending at $M_zf_{\rm ins} = 0.018$. In both waveform models, inspiral modifications influence the subsequent merger and ringdown phases through matching conditions. These differences mean that the \ac{LVK} and forecast bounds are not strictly like-for-like measurements. Nevertheless, the \ac{LVK} results are a useful order-of-magnitude benchmark to compare our results against, and to assess the improvement that different future \ac{GW} detectors will provide. In fact, we find that the trends of our constraints with \ac{PN} orders are broadly consistent with those of the \ac{LVK} bounds. 

\begin{figure*}[t]
    \includegraphics[width=\textwidth]{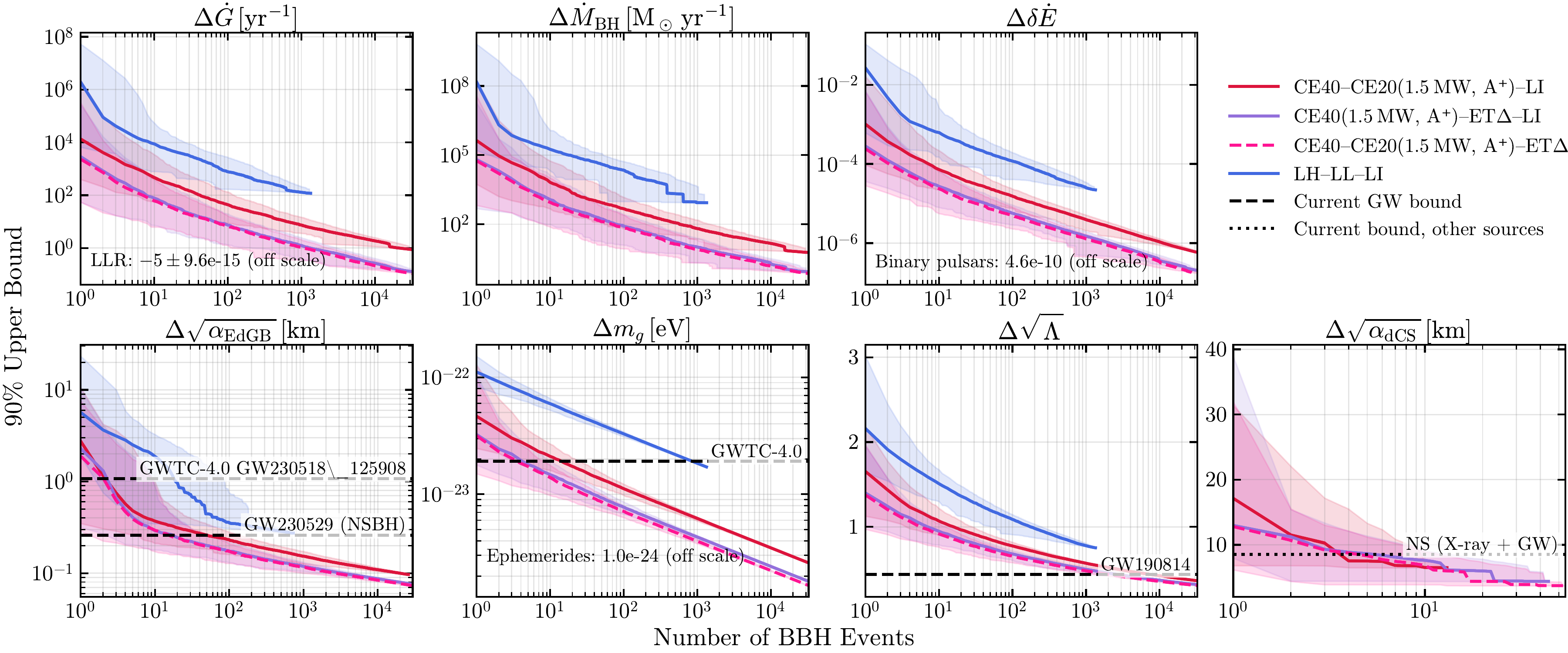}
    \caption{Forecast 90\% upper bounds on parameters of specific modified theories of gravity for representative \ac{XG} networks. The curves show medians over $500$ random catalog orderings, while shaded regions span the  5\textsuperscript{th}--95\textsuperscript{th} percentile ranges. For \ac{dCS} and \ac{EdGB} gravity, only events passing the small-coupling condition $\zeta_{\rm dCS/EdGB} < 0.1$ are included. Black dashed and dotted lines denote existing \ac{GW} and non-\ac{GW} bounds, respectively. Bounds outside the plotted range are noted in the relevant panels. Bounds reported at 99.7\% ($m_g$, planetary ephemerides) and 95\% ($\sqrt{\Lambda}$) were rescaled to 90\% for comparison assuming a Gaussian posterior.}
    \label{fig:bounds on specific theories}
\end{figure*}

\subsection{Constraints on Specific Theories}

We now translate the constraints on agnostic \ac{PN} phase deviations into bounds on parameters of several specific extensions of \ac{GR}. The relevant mappings, including their mass and spin dependence, are provided in Appendix~\ref{sec:appendixjacobian}. Below we briefly describe the physical origin and \ac{PN} order of the leading corrections, and compare the forecast constraints with existing measurements. The theory parameters and existing observational constraints are summarized in Table~\ref{t:theories summary}. 

A class of modified gravity theories violates local position invariance, thereby breaking the strong equivalence principle. These theories promote Newton’s gravitational constant to a function of time $G(t)$ with a rate of change $\dot{G}$, and the resulting leading-order modification to the \ac{GW} phase enters at $-4$PN order~\cite{Yunes:2009bv}. Anomalous \ac{BH} mass loss $\delta\dot{M}$, such as enhanced evaporation predicted in some higher-dimensional extensions of \ac{GR}~\cite{Emparan:2002jp,Figueras:2011gd,Abdolrahimi:2012qi}, can produce phase corrections with the same frequency dependence. The two effects are therefore degenerate at the level of their leading \ac{PN} power, although their physical interpretation and mass dependence differ. The strongest existing constraints on $\dot{G}/G$ arise from Solar System observations~\cite{Biskupek:2020fem}. \ac{GW} measurements provide complementary tests at cosmological distances, with space-based detectors expected to provide the best probe for such strongly negative-PN effects~\cite{Yunes:2009bv,Littenberg:2018xxx,Carson:2019kkh,Barbieri:2022zge} (but see~\cite{Lau:2024idc} for caveats on astrophysical systematics). 

Additional radiative degrees of freedom can generate dipole emission, which enters the \ac{GW} inspiral phase at $-1$PN order and is especially important at low orbital frequencies~\cite{Will:2014kxa,Yunes:2013dva,Berti:2015itd}. In scalar-tensor theories, this radiation is controlled by differences in the scalar charges of the binary components, which can depend on their internal structure. Standard massless scalar-tensor theories generally do not endow stationary \acp{BH} with scalar monopole charges, so \ac{BBH} dipole radiation is absent in those cases. In \ac{EdGB} gravity, however, \acp{BH} can acquire scalar hair, leading to dipole emission with an amplitude governed by the the coupling $\alpha_{\rm EdGB}$~\cite{Yagi:2011xp,Yagi:2012gp,Julie:2019sab,Julie:2022huo}. Binary-pulsar observations provide stringent constraints on dipolar radiation in \ac{BNS} systems~\cite{Kramer:2021jcw}, while \ac{GW} observations have yielded bounds on the \ac{EdGB} coupling, such as $\sqrt{\alpha_{\rm EdGB}}\lesssim0.26\,\mathrm{km}$ in the analysis of Ref.~\cite{Gao:2024rel} (see also~\cite{Sanger:2024axs,Julie:2024fwy}). A recent hierarchical analysis put constraints on Einstein-scalar-Gauss-Bonnet gravity with O4 \ac{LVK} data~\cite{Swain:2026ecp}.

Dynamical Chern-Simons (\ac{dCS}) gravity introduces a parity-violating coupling between a scalar field and curvature, with coupling constant $\alpha_{\rm dCS}$~\cite{Alexander:2009tp}. Rotating \acp{BH} acquire a scalar dipole, rather than the scalar monopole responsible for the leading \ac{EdGB} dipole flux. For aligned-spin \acp{BBH}, the leading \ac{dCS} correction to the inspiral phase thus enters at $2$PN order and depends on the component spins. A constraint of $\sqrt{\alpha_{\rm dCS}}\leq 8.5 \text{km}$ has been reported using \ac{NS} observations and \ac{GW} measurements of tidal Love numbers~\cite{Silva:2020acr}. Interpreting \ac{BBH} constraints in \ac{dCS} and \ac{EdGB} gravity requires additional care, because the leading-order waveform corrections are derived in the small-coupling approximation~\cite{Carson:2019kkh, Che:2025sor}. %
In our analysis, we follow Ref.~\cite{Carson:2019kkh} and impose the requirement $\zeta < 0.1$, as defined in Appendix~\ref{sec:appendixjacobian}, when selecting events to place bounds on the coupling. Note that this threshold is less stringent than the condition $16\pi\alpha_{\rm dCS}^2/m_2^4$ imposed in Ref.~\cite{LIGOScientific:2026oim}, which considers the smallest scale in the binary, set by the secondary component mass $m_2$.

A nonzero graviton mass $m_g$ modifies the dispersion relation, introducing a frequency-dependent propagation delay and a leading $1$PN phase correction~\cite{Will:1997bb}. Unlike corrections to the binary's local dynamics, this effects acts during propagation and should in principle be incorporated throughout the inspiral, merger and ringdown. For consistency with our parametrized implementation at all other \ac{PN} orders, we apply the correction only to the inspiral phase. Our forecasts should therefore be understood as constraints within this restricted waveform prescription, rather than as a fully self-consistent massive-graviton propagation analysis.
Planetary ephemerides currently provide the most stringent bounds on $m_g$ in the static weak-field regime~\cite{Mariani:2023ubf}, while
\ac{GW} observations directly probe the propagation of  \ac{GW} radiation~\cite{LIGOScientific:2026fcf}. 

Finally, noncommutative gravity, motivated by approaches to quantum gravity such as string theory, promotes spacetime coordinates to noncommuting operators, modifying the binary dynamics and producing a leading $2$PN phase correction~\cite{Kobakhidze:2016cqh,Tahura:2018zuq}. This effect can be parametrized through the dimensionless noncommutativity scale $\Lambda$, as defined in Appendix~\ref{sec:appendixjacobian}. The best current bound, $\sqrt{\Lambda} < 0.46$ at 95\% credibility, has been obtained from GW190814 under the assumptions of Ref.~\cite{Song:2025dbf}.

We obtain theory-specific single-event uncertainties by propagating the Fisher covariances through the Jacobians of  Appendix~\ref{sec:appendixjacobian}, and combine events under the assumption that the physical theory parameter is common across the event catalog. This assumption is natural for universal coupling constants, 
but it requires care for phenomenological quantities such as dipole-radiation amplitudes or \ac{BH} mass-loss rates, whose values may depend on the source properties. In Fig.~\ref{fig:bounds on specific theories} we report the corresponding 90\% upper bounds ($1.645\,\sigma^{\rm same}$) as functions of the number of detections for our representative detector networks. As in Fig.~\ref{fig:constraints_bestnet}, we show both the median and the $90\,\%$ interval on constraints obtained over $500$ permutations of our catalog.

As for agnostic \ac{PN} deviations, the CE40--CE20--ET$\Delta$ network gives the tightest constraints on all the theory-specific parameters. For \ac{EdGB} and noncummutative gravity, the \ac{XG} forecast bounds improve on the current observational limits by factors of $\sim 5$ and $\sim1.5$, respectively. For \ac{dCS} gravity, only a very small subset of events passes the small-coupling condition $\zeta < 0.1$, but this is enough to improve over the existing limits~\cite{Silva:2020acr}. For the graviton mass, \ac{XG} networks improve over the current \ac{GW} bound by roughly an order of magnitude, approaching the scale of constraints from planetary ephemerides. For generic dipole radiation and time-varying $G$, existing binary-pulsar and Solar System measurements remain much more stringent than terrestrial \ac{XG} forecasts, by about 3 and 10 orders of magnitudes, respectively.

\section{Conclusions}
\label{sec:conclusions}

In this work, we investigate the capabilities of \ac{XG} ground-based \ac{GW} detectors to constrain deviations from \ac{GR} in the inspiral phase of \ac{BBH} mergers. We implement parametrized \ac{PN} phase modifications at arbitrary order in the \texttt{IMRPhenomD} and \texttt{IMRPhenomHM} waveform model within the Fisher package \texttt{gwfast}. We adopt astrophysically-motivated \ac{BBH} populations consistent with \ac{LVK} observations, and consider several different detector networks and \ac{CE} configurations. We combine single-event Fisher-matrix forecasts across one-year catalogs under different assumptions about the distribution of deviations, and translate the resulting bounds into constraints on several specific modified theories of gravity.

We find that networks including \ac{CE} and \ac{ET} can improve current bounds on parametrized inspiral deviations by approximately $1.5$--$3$ orders of magnitude after one year of observation. In several cases, only one or two detections with these networks are sufficient to reach the constraints obtained from current \ac{LVK} catalogs. Improvements thus arise not only from the substantially larger number of detectable events, but also from the greater precision of individual-event measurements. The relative importance of these contributions depends on the \ac{PN} order: negative-\ac{PN} constraints are dominated by a relative small number of particularly informative events, whereas higher-order corrections benefit more uniformly from the accumulation of information across the catalog.

Our results highlight the importance of low-frequency sensitivity for inspiral tests of \ac{GR}. Lowering the \ac{CE} low-frequency cutoff from $15\,\rm{Hz}$ to $7\,\rm{Hz}$ improves the cumulative constraints by factors of approximately $5$--$5.5$ at $-4$PN and $3$ at $-1$PN, compared to more modest improvements of $1.3$--$1.6$ at positive \ac{PN} orders. These gains are driven primarily by the additional inspiral cycles accessible at lower frequencies, rather than by an increase in the number of detections. For negative-PN constraints, the impact of the low-frequency cutoff is considerably larger than that of the circulating laser power and mirror-coating technology choices for \ac{CE}, which change the bounds by factors of approximately $1.1$--$1.3$. For positive-\ac{PN} constraints, the impact of \ac{CE} low-frequency cutoff is instead comparable to the impact of the design choices. The inclusion of \ac{ET} provides substantial improvements over networks containing only \ac{CE} and LIGO interferometers, particularly at negative \ac{PN} orders, due to the better low-frequency sensitivity of \ac{ET} compared to \ac{CE}.

We investigate how different assumptions about the population distribution of deviations affect the resulting constraints. Assuming a common deviation across events, cumulative uncertainties generally scale as $N_{\rm obs}^{-1/2}$, while the log Bayes factors for independent deviations increasingly favor \ac{GR} with an approximate linear scaling with $N_{\rm obs}$. Both trends can however be modified when a significant fraction of events is particularly informative or uninformative, respectively. A hierarchical analysis assuming a Gaussian population of deviations yields a mean and intrinsic dispersion consistent with zero, as expected for \ac{GR} injections. We find that including statistical noise fluctuations in the single-event maximum-likelihood estimates appreciably weakens the population-predictive bounds, highlighting the importance of accounting for noise-induced scatter in population-level forecasts. These results provide useful benchmarks for future studies of waveform-modeling systematics and their impact on catalog-level constraints. 

We have translated our agnostic constraints into bounds on several modified theories of gravity. We find that \ac{XG} detector networks significantly improve current constraints on the coupling parameters of several of these theories. In particular, our forecasts indicate improvements by a factor of $\sim 5$ for \ac{EdGB} gravity, a factor of $\sim 1.5$ for noncommutative gravity, and an order of magnitude for the graviton mass. Conversely, existing bounds on a time-varying gravitational constant and generic dipole radiation from Solar System observations and binary pulsars remain substantially stronger than our
forecasts, although \ac{XG} detectors provide complementary constraints in different physical regimes.

In Appendix~\ref{sec:appendixhm} we also study the impact of higher-order harmonics on the agnostic-deviation constraints, finding that their inclusion improves the catalog-level bounds by factors of $\sim$1.2--2.4, depending on the \ac{PN} order. Interestingly, we find that higher modes can also significantly improve the constraints for nearly equal-mass binaries in \ac{XG} networks. This effect is absent in the LIGO $\mathrm{A}^+$ network, and it is associated with the additional information carried by otherwise suppressed harmonics.

Finally, we point out some important caveats in our analysis. First, we employ quasi-circular, spin-aligned waveform models, neglecting effects such as orbital eccentricity and spin precession, which can introduce systematic biases in parametrized tests of \ac{GR}~\cite{Saini:2023rto}. Moreover, while we account for statistical noise fluctuations, we neglect systematic shifts in the maximum-likelihood estimates arising from waveform-modeling inaccuracies~\cite{Chandramouli:2024vhw}, non-Gaussian noise transients~\cite{Kwok:2021zny}, and detector calibration uncertainties~\cite{Essick:2022vzl}. Such effects may become particularly significant for the high-SNR events and large catalogs expected with \ac{XG} detectors, potentially mimicking deviations from \ac{GR} both at the single-event and at the population level~\cite{Moore:2021eok,Hu:2022bji,Gupta:2024gun}. Our results should therefore be interpreted as optimistic forecasts. We leave a detailed exploration of these effects to future work. 

\begin{acknowledgments}
E.B., T.N., F.I., and L.R. are supported by NSF Grants No.~AST-2606672, No.~PHY-2513337, No.~PHY-090003, and No.~PHY-20043, by the Simons Foundation [MPS-SIP-00001698, E.B.], and by the Simons Foundation International [SFI-MPS-BH-00012593-02]. This project has received funding from the European Union’s Horizon Europe research and innovation programme under the Marie Skłodowska-Curie Staﬀ Exchanges grant agreement No.~101299389 (STRONG).
The work of F.I. is supported by a Miller Postdoctoral Fellowship. L.R. is funded by the Deutsche Forschungsgemeinschaft (DFG, German Research Foundation) through the Gottfried Wilhelm Leibniz Program (BU 3346/1-1).
Part of this work was carried out at the Advanced Research Computing at Hopkins (ARCH) core facility (\url{https://www.arch.jhu.edu/}), which is supported by the NSF Grant No. OAC-1920103.
\end{acknowledgments}

\appendix

\section{Mapping to specific theories}
\label{sec:appendixjacobian}

In this appendix we describe how the constraints on parametrized \ac{PN} phase deviations can be translated into bounds on parameters of specific modified theories of gravity. We build on the \ac{ppE} mappings collected in the literature~\cite{Perkins:2020tra}, relating the \ac{ppE} phase coefficient $\beta$ to the deviation parameter $\delta\phi$, and then propagating the corresponding measurement uncertainties to the specific parameters of various theories.

\subsection{From ppE constraints to \texorpdfstring{$\delta\phi$}{deviation parameters}}

For the dominant (2,2) mode, the phase modification we introduce at relative $i/2$ \ac{PN} order takes the form
\begin{equation}
    \Delta\Psi(f) = \frac{3}{128\eta v^5(f)}q_i v^i(f)\,,
    \label{eq:pn_phase_deviation}
\end{equation}
where the coefficient $q_i$ distinguishes fractional from absolute deviations:
\begin{equation}
    q_i =
    \begin{cases}
      \phi_i^{\rm GR}\,\delta\phi_i,
      & \phi_i^{\rm GR}\neq 0\,,\\
      \delta\phi_i,
      & \phi_i^{\rm GR}=0\,.
    \end{cases}
\end{equation}
In the \ac{ppE} framework, the corresponding phase correction is conventionally written as
\begin{equation}
    \Delta\Psi_{\rm ppE}(f) = \beta(\pi\mathcal{M}_zf)^{b/3}\,,
    \label{eq:ppe_phase_deviation}
\end{equation}
where $\beta$ is the deviation parameter. Since $(\pi\mathcal{M}_z f)^{1/3}=\eta^{1/5}v$, matching the frequency powers and coefficients yields
\begin{equation}
    \beta = \frac{3}{128\eta^{i/5}}q_i\,,\quad\,b=i-5\,.
    \label{eq:beta_deltaphi_conversion}
\end{equation} 
Hence, $\beta$ is proportional to the dimensionless deviation parameter, with
\begin{equation}
    \frac{\partial\beta}{\partial\delta\phi_i}
    =\frac{3}{128\eta^{i/5}}
    \begin{cases}
       \phi_i^{\rm GR}, & \phi_i^{\rm GR}\neq 0\,,\\
       1, & \phi_i^{\rm GR}=0\,.
    \end{cases}    
\end{equation}
This correspondence refers to the (2,2) inspiral phase; our waveform implementation also propagates the underlying phase modification to higher harmonics, as described in the main text.

Let us denote with $\vec{\lambda}$ the parameters used in our Fisher analysis with covariance matrix $\Sigma$, and let $\vec{\lambda_}{\rm theory}$ be a new set of parameters that includes a coupling parameter $\alpha$ characterizing a particular modified theory. The transformed covariance matrix on the new parameters is
\begin{equation}
    \Sigma_{\rm theory} = J\cdot\Sigma\cdot J^{\rm T}\,,    \qquad
    J_{ab}=\frac{\partial\lambda_{\rm theory}^a}{\partial\lambda^b}\,.
    \label{eq:jacobian}
\end{equation}
where $J$ is the Jacobian of the transformation, and $(\cdot)^{\rm T}$ is the transpose operation. For all the mappings we consider, $\alpha$ is proportional to $\beta$, with a proportionality factor that can depend on the binary component masses, spins or redshift. Evaluated at the \ac{GR} point ($\beta=0$), derivatives of $\alpha$ with respect to the source parameters vanish. Consequently, the variance reduces to
\begin{equation}
    \sigma_{\alpha}^2 = \left(\frac{\partial\alpha}{\partial\beta_i}\right)^2\left(\frac{\partial\beta_i}{\partial\delta\phi_i}\right)^2\sigma_{\delta\phi_i}^2\,, 
\end{equation}
where $\sigma^2_{\delta\phi_i}$ is the marginalized single-event variance obtained from $\Sigma$, and the relevant \ac{ppE} Jacobian terms $\partial\alpha/\partial\beta_i$ are provided below. 

For theories in which the waveform correction is quadratic in the coupling, we take $\alpha$ to be the square of the coupling, rather than the coupling itself. This prevents the Jacobian from being singular at the \ac{GR} point $\alpha=0$. We neglect waveform modifications beyond the leading \ac{ppE} phase term, and assume that the small-coupling approximation is valid whenever it is necessary. 

\subsection{Theory mappings}

We now list the $\partial\alpha/\partial\beta_i$ Jacobian terms for all the theories we consider, and the corresponding $\alpha$ parameter. 

\paragraph{Time-varying gravitational constant ($-4$PN).}
A secular variation of Newton's gravitational constant modifies both the conservative dynamics and radiation reaction of a compact binary, producing a leading $-4$PN correction to the inspiral phase~\cite{Yunes:2009bv}. 
In the phenomenological limit, the \ac{ppE} deviation parameter~\cite{Yunes:2009bv} is
\begin{equation}
    \beta_{\rm{\dot{G}}} = - \frac{25}{65536}\frac{\dot{G}\mathcal{M}_z}{1+z}\,,
\end{equation}
where $\dot{G}=dG/dt$ is the rate of change of the gravitational constant at coalescence. The corresponding Jacobian term is then
\begin{equation}
    \frac{\partial\alpha_{\rm{\dot{G}}}}{\partial\beta_{\rm{\dot{G}}}} = \left(\frac{\partial\beta_{\rm{\dot{G}}}}{\partial\dot{G}}\right)^{-1} = - \frac{65536}{25}\frac{1+z}{\mathcal{M}_z}\,.
\end{equation}

\paragraph{Anomalous \ac{BH} evaporation ($-4$PN).}
Several high-energy theories beyond four-dimensional \ac{GR} predict that \acp{BH} evaporate at a different rate compared to standard \ac{GR}~\cite{Emparan:2002jp,Figueras:2011gd,Abdolrahimi:2012qi,Berti:2018cxi}. Regardless of the physical origin of this difference, the leading-order \ac{ppE} deviation can be written as~\cite{Yagi:2011yu}
\begin{equation}
    \beta_{\rm BHE} = \frac{25}{851968}\,\frac{3-26\eta+34\eta^2}{\eta^{2/5}(1-2\eta)}\,\dot{M}\,,
\end{equation}
where $\dot{M}=dM/dt$ is the anomalous evaporation rate. The \ac{ppE} Jacobian is
\begin{equation}
    \frac{\partial\alpha_{\rm{BHE}}}{\partial\beta_{\rm{BHE}}}\!=\! \left(\frac{\partial\beta_{\rm{BHE}}}{\partial\dot{M}}\right)^{-1}\!\!=\!\frac{851968}{25}\,\frac{\eta^{2/5}(1-2\eta)}{3-26\eta+34\eta^2}\,.    
\end{equation}

\paragraph{Generic dipole radiation ($-1$PN).}
In GR, the leading-order radiative contribution of an isolated compact binary is quadrupolar. Additional radiative degrees of freedom can produce dipole emission, increasing the energy loss and accelerating the inspiral.  
A phenomenological lading dipole-flux correction can be parametrized by a dimensionless coefficient $\delta\dot{E}$, for which~\cite{Chamberlain:2017fjl}
\begin{equation}
    \beta_{\rm{dipole}} = -\frac{3}{224}\eta^{2/5}\,\delta\dot{E}\,,
    \label{eq:dipoledev}
\end{equation}
and hence
\begin{equation}
    \frac{\partial\alpha_{\rm{dipole}}}{\partial\beta_{\rm{dipole}}} = \left(\frac{\partial\beta_{\rm{dipole}}}{\partial\delta\dot{E}}\right)^{-1} = -\frac{224}{3}\eta^{-2/5}\,.   
\end{equation}

\paragraph{Einstein-dilaton-Gauss-Bonnet ($-1$PN).}
The deviation of Eq.~\eqref{eq:dipoledev} is written in terms of a generic change in the binary's energy flux $\delta\dot{E}$. Once a specific theory is considered, this term becomes a function of the binary parameters and of any fundamental constants of the theory. A prominent example in the literature is \ac{EdGB} gravity~\cite{Gross:1986mw}, where a scalar field couples with the Gauss-Bonnet curvature invariant. In this theory \acp{BH} can carry scalar monopole charges, whose difference leads to additional dipole radiation during the inspiral~\cite{Yagi:2011xp,Yagi:2012gp,Julie:2019sab,Julie:2022huo}. At leading order in the small coupling expansion, the \ac{ppE} coefficient is~\cite{Nair:2019iur}
\begin{align}
    \beta_{\rm{EdGB}}\!&=\!-\frac{5}{7168}\frac{\zeta_{\rm{EdGB}}}{\eta^{18/5}}\frac{(m_{1z}^2s_2^{\rm{EdGB}}\!-\!m_{2z}^2s_1^{\rm{EdGB}})^2}{M_z^4}\,, \\
    s_i^{\rm{EdGB}}\!&\equiv\!\frac{2[(1-\chi_{iz}^2)^{1/2}-1+\chi_{iz}^2]}{\chi_{iz}^2}\,.
\end{align}
Here, $\zeta_{\rm{EdGB}}$ is a dimensionless parameter related to the coupling constant of the theory $\alpha_{\rm EdGB}$ by
\begin{equation}
    \zeta_{\rm{EdGB}}=\frac{16\pi\alpha_{\rm EdGB}^2(1+z)^4}{M_z^4}\,.
\end{equation}
The quantities $s_i^{\rm{EdGB}}$ are scalar-charge factors which depend on the aligned spin components $\chi_{iz}$. 

Since the coupling constant enters quadratically in the \ac{ppE} deviation, we compute the mapping on the squared parameter $\alpha_{\rm{EdGB}}^2$:
\begin{equation}
\begin{aligned}
    \frac{\partial\alpha^2_{\rm{EdGB}}}{\partial\beta_{\rm{EdGB}}}\!=\!&-\frac{7168}{5}\,\frac{M_z^4\ \eta^{18/5}}{(m_{1z}^2s_2^{\rm{EdGB}}\!-\!m_{2z}^2s_1^{\rm{EdGB}})^2} \\ 
    &\times\frac{M_z^4}{16\pi(1+z)^4}\,.
\end{aligned}
\end{equation}
The $1\sigma$ bounds on the squared parameter obtained via this mapping can then be converted into bounds on the physically meaningful quantity, the characteristic lengthscale $\sqrt{\alpha_{\rm{EdGB}}}$. 

\paragraph{Modified dispersion (1PN).} 
In \ac{GR}, gravitons are assumed to be massless. If this assumption is relaxed, the graviton is assigned a massive-particle dispersion relation $E^2 = p^2 + m_g^2$, where $E$ is the graviton energy, $p$ its momentum and $m_g$ its rest mass. The now nonlinear relation between energy and momentum causes the \ac{GW} group velocity to become frequency dependent. This introduces a \ac{ppE} phase deviation
\begin{align}
    \beta_{\rm MG} & = \pi^2\,\frac{D_0}{1+z}\,\frac{\mathcal{M}_z}{\lambda_g^2}\,, \\
    D_0 & \equiv (1+z)\,\int_0^z\frac{1}{H(z')}\,\frac{dz'}{(1+z')^2}\,,
\end{align}
where $D_0$ is a new cosmological distance analogous to the luminosity distance, $\lambda_g=h/m_g$ is the Compton wavelength of the graviton, $h$ the Planck constant, and $H(z)$ the Hubble expansion rate at redshift $z$~\cite{Will:1997bb,Berti:2004bd}. Since the correction is proportional to $m_g^2$, the appropriate Jacobian is
\begin{equation}
    \frac{\partial m_g^2}{\partial\beta_{\rm{MG}}} = \frac{1+z}{\pi^2 D_0}\,\frac{h^2}{\mathcal{M}_z}\,.
\end{equation}
The inferred uncertainty on $m_g^2$ is subsequently mapped to an upper bound on the physical graviton mass $m_g$.

\begin{figure*}[t]
    \includegraphics[width=\textwidth]{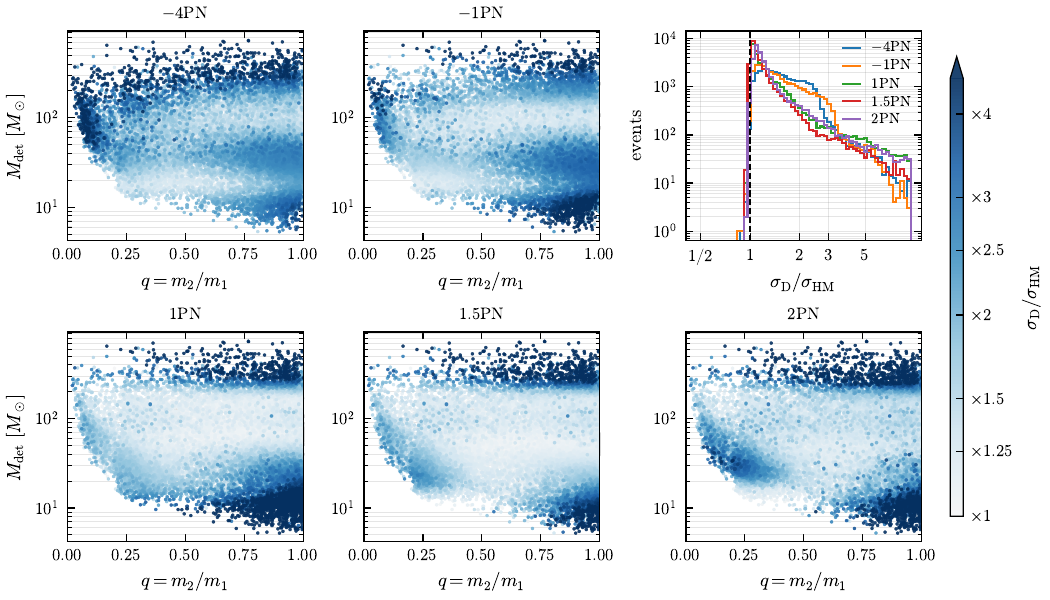}
    \caption{Ratio of the single-event uncertainties on deviation parameters obtained with \texttt{IMRPhenomD} and \texttt{IMRPhenomHM}, $\sigma_{\rm D}/\sigma_{\rm HM}$, as a function of the mass ratio $q=m_2/m_2\leq 1$ and detector-frame total mass $M_{\rm det}$, for the CE40--CE20$(1.5\,\rm{MWs},\rm{A}^+)$--ET$\Delta$ network. Uncertainty ratios greater than unity indicate tighter constraints when higher-order modes are included. The top right panel shows the histogram of the ratio across the detected population for different \ac{PN} orders. We set $f_{\rm low}=7\,\rm{Hz}$ for \ac{CE}.}
    \label{fig:scatter_hm_vs_d}
\end{figure*}

\paragraph{Dynamical Chern-Simons (2PN).}
Several attempts at unifying quantum mechanics and \ac{GR} involve the addition to the action of terms quadratic in curvature coupled to additional fields. \ac{EdGB} gravity is one such example which is parity-preserving and causes modifications to the \ac{GW} phase at negative \ac{PN} orders. A quadratic theory that does not preserve parity and introduces \ac{GW} phase corrections at positive \ac{PN} orders is \ac{dCS} gravity~\cite{Alexander:2009tp}. This theory introduces an additional odd-parity quadratic curvature term into the action, which is coupled to an odd-parity pseudoscalar field. For spinning binaries, the theory modifies both the conservative dynamics and radiative energy loss, producing a leading 2PN phase correction. The corresponding \ac{ppE} deviation in the small-coupling approximation is~\cite{Nair:2019iur}
\begin{align}
    \beta_{\rm{dCS}}\!\!&=\!\frac{\zeta_{\rm{dCS}}}{\eta^{14/5}}\Bigg[\!\!-\!\frac{5}{8192}\,\frac{(m_{1z}s_2^{\rm{dCS}}\!-\!m_{2z}s_1^{\rm{dCS}})^2}{M_z^2} \\
    & +\!\frac{15075}{114688}\,\frac{m_{2z}^2\chi_{1z}^2\!-\!\frac{350}{201}m_{1z}m_{2z}\chi_{1z}\chi_{2z}\!+\!m_{1z}^2\chi_{2z}^2}{M_z^2}\!\Bigg]\,, \nonumber \\
    s_i^{\rm{dCS}}\!\!&\equiv\!\frac{1\!+\!\chi_{iz}^4\!\!-\!(1\!-\!\chi_{iz}^2)^{1/2}\!\!-\!\chi_{iz}^2[\frac{3}{2}\!-\!(1\!-\!\chi_{iz}^2)^{1/2}]}{\chi_{iz}^3}\,.    
\end{align}
Here, $\zeta_{\rm dCS}$ is related to the coupling parameter by 
\begin{equation}
    \zeta_{\rm dCS}=16\pi\alpha_{dCS}^2(1+z)^4/M_z^4\,,
\end{equation}
while the quantities $s_i^{dCS}$ are spin-dependent scalar-charge factors. Introducing the dimensionless mass--spin combination
\begin{align}
    \mathcal{A}_{\rm dCS}
    \!\equiv
      &\!-\!\frac{5}{8192}\,
       \frac{\bigl(m_{1z}s_2^{\rm dCS}
                     -m_{2z}s_1^{\rm dCS}\bigr)^2}{M_z^2}
      \\
    &\!+\!
      \frac{15075}{114688}
      \frac{m_{2z}^2\chi_{1z}^2
      \!-\!\frac{350}{201}m_{1z}m_{2z}\chi_{1z}\chi_{2z}
      \!+\!m_{1z}^2\chi_{2z}^2}{M_z^2}\,,\nonumber
\end{align}
the Jacobian on the quadratic coupling parameter takes the compact form
\begin{equation}
    \frac{\partial\alpha_{\rm dCS}^2}{\partial\beta_{\rm dCS}}
    =\frac{\eta^{14/5}M_z^4}
           {16\pi(1+z)^4\,\mathcal{A}_{\rm dCS}}\,.
    \label{eq:dcs_jacobian}
\end{equation}
We then recast the inferred bounds on $\alpha_{\rm dCS}^2$ into constraints on the length scale parameter $\sqrt{\alpha_{\rm dCS}}$.

\paragraph{Noncommutative gravity (2PN).}
In a phenomenological model of noncommutative spacetime, the \ac{GR} coordinates are promoted to operators with a non-trivial commutation relation $[\hat{x}^\mu,\hat{x}^\nu]=i\theta^{\mu\nu}$, where $\theta^{\mu\nu}$ is a real, constant antisymmetric tensor. %
The leading \ac{ppE} phase deviation associated to this theory is
\begin{equation}
    \beta_{\rm NC} = -\frac{75}{256}\,\eta^{-4/5}\,(2\eta-1)\,\Lambda^2\,,
\end{equation}
where $\Lambda^2=\theta^{0i}\theta_{0i}/(l_pt_p)^2$, with $l_p$ and $t_p$ denoting the Planck length and time, respectively. The quantity $\sqrt{\Lambda}$ defines the energy scale of noncommutativity relative to the Planck scale. The Jacobian on $\Lambda^2$ is
\begin{equation}
    \frac{\partial\Lambda^2}{\partial\beta_{\rm{NC}}} = -\frac{256}{75}\frac{\eta^{4/5}}{2\eta-1}\,,
\end{equation}
and the associated constraints can then be converted into bounds on $\sqrt{\Lambda}$. 

\section{Impact of higher-modes}
\label{sec:appendixhm}

\begin{figure*}[t]
    \includegraphics[width=\textwidth]{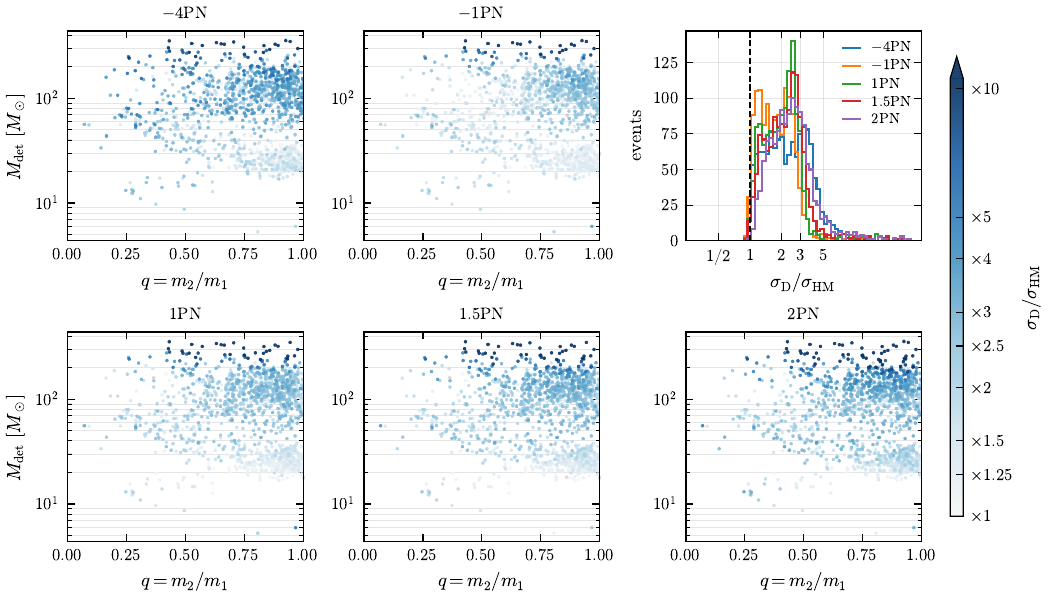}
    \caption{Same as Fig.~\ref{fig:scatter_hm_vs_d}, but for the LH--LL--LI network.}
    \label{fig:scatter_hm_vs_d_9a}
\end{figure*}

In this appendix we investigate the impact of higher-order modes on parametrized inspiral tests of \ac{GR} by comparing both single-event and cumulative constraints obtained with \texttt{IMRPhenomD} and \texttt{IMRPhenomHM}. The latter waveform model includes the (2, 1), (3, 3), (3, 2), (4, 4), and (4, 3) modes in addition to the dominant (2, 2) mode~\cite{London:2017bcn}. 

The relative contribution of higher-order modes depends primarily on the mass ratio, total mass, and inclination of the binary. At leading \ac{PN} order, the amplitudes of the odd-$m$ modes (2, 1), (3, 3) and (4, 3) are proportional to the normalized mass difference $\delta = (m_1 - m_2)/M=\sqrt{1-4\eta}$ and thus vanish for equal-mass binaries. On the other hand, the even-$m$ modes (3, 2) and (4, 4) scale with $(1 - 3\eta)$, and remain non-zero for $q = 1$~\cite{Berti:2007fi,Kidder:2007rt}. Spin-dependent contributions can also generate odd-$m$ radiation, particularly in the (2,1) mode, even for equal-mass binaries with unequal component spins. The relative amplitudes of all higher modes increase with the orbital velocity $v$, making them particularly relevant during the late inspiral and merger. Moreover, their different frequency content can extend the observable signal to higher frequencies, especially for massive systems whose dominant-mode inspiral lies only partially within the detector band. For these reasons, higher modes are expected to give a larger contribution for more massive systems~\cite{London:2017bcn}. %

In Fig.~\ref{fig:scatter_hm_vs_d} we show the ratio of single-event uncertainties $\sigma_{\rm D}/\sigma_{\rm HM}$ obtained using the \texttt{IMRPhenomD} and \texttt{IMRPhenomHM} model for the CE40--CE20$(1.5\,\rm{MWs},\rm{A}^+)$--ET$\Delta$ network. As expected, the inclusion of higher modes generally improves the constraints for more asymmetric binaries, where subdominant modes contribute more strongly to the observed signal. The improvements are particularly significant for intermediate- and high-mass systems at higher \ac{PN} orders (1.5PN and 2PN). In these cases, the additional information from higher modes helps to break the degeneracies between the deviation parameter, the component spins and coalescence phase $\Phi_c$ of the binary. For the most massive systems, however, only a limited portion of the inspiral lies within the detector band. Since the parametrized deviations are introduced in the inspiral and propagated to later stages through the waveform's matching conditions, the corresponding improvements may partly reflect information carried by the phenomenological continuation of the deviation into merger and ringdown, rather than a direct measurement of the modified inspiral phase. These forecasts should therefore be interpreted with caution, as also discussed in Ref.~\cite{Begnoni:2025mtz}. 

\begin{figure*}[t]
    \includegraphics[width=\textwidth]{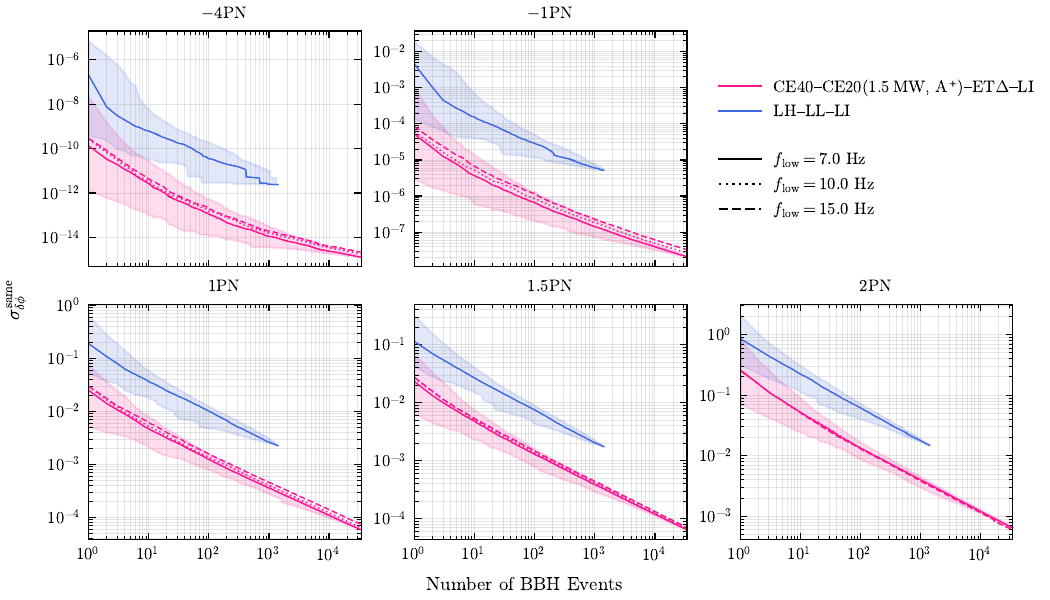}
    \caption{Cumulative constraints $\sigma_{\rm{\delta \phi}}^{\rm same}$ obtained with \texttt{IMRPhenomHM} for the CE40--CE20$(1.5\,\rm{MWs},\rm{A}^+)$--ET$\Delta$ and LH--LL--LI networks. The lines show the median cumulative bounds over 500 random orderings of the event catalog, while the shaded regions represent the 5\textsuperscript{th}--95\textsuperscript{th} percentile intervals. For the CE40--CE20$(1.5\,\rm{MWs},\rm{A}^+)$--ET$\Delta$ network, solid, dotted and dashed lines correspond to \ac{CE} low-frequency cutoffs of 7, 10 and 15\,Hz, respectively.}
    \label{fig:constraints_IMRPhenomHM}
\end{figure*}

Interestingly, we also find improved constraints for some low-mass binaries approaching $q \rightarrow 1$, despite the suppression of several higher-order modes in this regime. For these events, the marginalized bounds improve through the reduced correlation of the deviation coefficients with other intrinsic parameters, in particular the symmetric mass ratio $\eta$. This behavior can be qualitatively understood from the structure of the Fisher matrix, which depends on waveform derivatives and not just on the mode amplitudes. Although the leading-order amplitudes of odd-$m$ modes vanish as $q \rightarrow 1$ in the absence of spin asymmetry, their derivative with respect to the mass ratio need not vanish. Thus, the absence or suppression of these modes can still provide information about the binary parameters, potentially reducing correlations with the deviation coefficients %
For instance, for an event with $q = 0.96$ and $\mathcal{M}_c = 2.6\,{\rm M_\odot}$, the correlation coefficient between $\eta$ and $\delta\phi_{-8}$ decreases from $-0.88$ to $-0.13$ when higher modes are included, while the $d_L$--$\iota$ correlation, which higher modes can only break through their amplitude, remain approximately unchanged. This suggest that the improvement in this region of the parameter space is primarily driven by additional information about the intrinsic parameters rather than breaking of the extrinsic-parameter degeneracies.

The size of this effect when including higher-order modes depends on the \ac{PN} order, reflecting different correlations between the deviation parameters and the intrinsic binary parameters. At $-4$PN and $-1$PN, the deviations are strongly correlated with the chirp mass, so an improved reconstruction of the symmetric mass ratio can only reduce their uncertainty indirectly, through correlations among the mass parameters. At $1$PN and $2$PN, the deviations have the same leading frequency dependence as \ac{GR} phase contributions involving $\eta$, making the reduction of mass-ratio degeneracies particularly relevant. %
At $1.5$PN, correlations with the spin-orbit term instead play an important role, thus the improvement in the near-equal mass region is correspondingly weaker.

A similar assessment on the impact of higher-order modes in constraining \ac{PN} phase deviations from \ac{GR} was performed in Ref.~\cite{Begnoni:2025mtz}, albeit mostly for current \ac{GW} detectors. The authors found that the improvement from including higher modes generally increases with chirp mass, without reporting the corresponding feature at $q \to 1$. Besides the differences in the astrophysical population and detector configurations, their analysis modifies only the nonspinning contributions to the \ac{PN} coefficients, whereas we modify the full coefficients. This difference affects the absolute bounds but not the relative gain $\sigma_{\rm D}/\sigma_{\rm HM}$, since the two choices differ by an event-dependent rescaling of $\delta\phi_p$ that cancels in the ratio. 

For a more direct comparison with Ref.~\cite{Begnoni:2025mtz}, in Fig.~\ref{fig:scatter_hm_vs_d_9a} we show the same uncertainty ratio for the LH--LL--LI network. %
In this case, the improvement from including the contributions of higher order modes is confined to high-mass systems, and the improvement for low-mass, near-equal-mass binaries is no longer present. %
This further suggests that the improvement in the latter region of the parameter space is associated with the substantially greater sensitivity and broader frequency coverage of \ac{XG} networks, which allow weaker higher-order contributions to provide additional information about the binary parameters.

Finally, in Fig.~\ref{fig:constraints_IMRPhenomHM} we show the cumulative constraints on \ac{GR} deviations obtained with the \texttt{IMRPhenomHM} waveform model. For simplicity, we assume a common deviation parameter across the events, and compute the cumulative constraints as in Fig.~\ref{fig:constraints_bestnet}. We consider only two representative networks, namely the best possible \ac{XG} network CE40--CE20$(1.5\,\rm{MWs},\rm{A}^+)$--ET$\Delta$ and the LIGO network LH--LL--LI, and we also study the impact of \ac{CE} low-frequency cutoff. The qualitative dependence on the number of events, network configuration, and \ac{PN} order remains consistent with the dominant-mode results, but the inclusion of higher-order modes leads to tighter bounds for all \ac{PN} orders considered. For the CE40--CE20$(1.5\,\rm{MWs},\rm{A}^+)$--ET$\Delta$ network with $f_{\rm low}=7\,\rm{Hz}$ for \ac{CE}, the constraints from the entire catalog improve by factors of $\sim$2.4, $\sim$2.4, $\sim$1.4, $\sim$1.2, and $\sim$1.3 at $-4$\,PN, $-1$\,PN, $1$\,PN, $1.5$\,PN, and $2$\,PN, respectively. As the \ac{CE} low-frequency cutoff increases, the relative improvement from higher modes decreases at $-4$\,PN, $-1$\,PN, and $1$\,PN, but increases at $1.5$\,PN and $2$\,PN orders. This behavior reflects once again the different frequency dependence of the parametrized deviations and the relative importance of higher harmonics in the observable signal. In particular, for higher \ac{PN} orders, where the deviations are more sensitive to the late inspiral, higher modes can provide additional information that partly compensates for the loss of low-frequency sensitivity. 

\bibliography{ppe_xg_forecast}

\end{document}